\documentclass[reprint,twocolumn]{revtex4}
\usepackage{amsfonts}
\usepackage{amsmath}
\usepackage{amssymb}
\usepackage{charter}
\usepackage{subfigure}
\usepackage{graphicx}
\usepackage{float}

\begin{document}

\title{Quantum limits on the charging waveform of batteries}
\author{Shoukang Chang$^{1}$}
\author{Hui Cao$^{1}$}
\author{Wei Ye$^{2}$}
\author{Huan Zhang$^{3}$}
\author{Ying Xia$^{3}$}
\author{Yingying Zhang$^{1}$}
\author{Lu Qin$^{1}$}
\author{Wuming Liu$^{1,4}$}
\author{Shao-Ming Fei$^{1,5}$}
\thanks{Contact author:feishm@cnu.edu.cn}
\author{Zunlue Zhu$^{1}$}
\thanks{Contact author: zl-zhu@htu.cn}
\author{Xingdong Zhao$^{1}$}
\thanks{Contact author: phyzhxd@gmail.com}
\affiliation{$^{{\small 1}}$\textit{School of Physics, Henan Normal University, Xinxiang
453007, China}\\
$^{{\small 2}}$\textit{School of Information Engineering, Nanchang Hangkong
University, Nanchang 330063, China}\\
$^{{\small 3}}$\textit{Department of Physics, Weinan Normal University,
Wei'nan 714099, China}\\
$^{{\small 4}}$\textit{Beijing National Laboratory for Condensed Matter
Physics, Institute of Physics, Chinese Academy of Sciences, Beijing 100190,
China}\\
$^{{\small 5}}$\textit{School of Mathematical Sciences, Capital Normal
University, Beijing 100048, China}
}

\begin{abstract}
How rapidly can the charging power of a quantum battery change? We establish
a hierarchy of matrix and scalar bounds on the charging waveform by jointly
constraining successive time derivatives of the stored energy. We derive
their saturation conditions and show how invariant observables can tighten
these bounds. In a three-level battery with a dark state, the power and its
rate of change jointly saturate the second-order scalar bound even when the
power is far below the corresponding first-order bound. For this protocol,
the minimum order required for saturation varies from two to four during
charging process.
\end{abstract}

\maketitle

\textit{Introduction}---How fast can a quantum battery be charged? This
question has motivated extensive research into the fundamental limits of
quantum energy storage \cite{1,2,3} and the roles of coherence \cite{4,5},
entanglement \cite{6,7}, and collective interactions in charging processes 
\cite{8,9,10}. The instantaneous charging power, defined as the first time
derivative of the stored energy, quantifies the rate of energy transfer to
the battery. During a single charging process, however, the same
instantaneous power can occur at two different times, with the power
increasing at one time and decreasing at the other. These situations are
distinguished by the second time derivative of the stored energy, which we
refer to as the power ramp. Given the instantaneous charging power, how
rapidly can it increase or decrease? More generally, what quantum
constraints govern the successive time derivatives of the stored energy?

Bounds on charging power have been established in terms of the energy
variance and the Fisher information associated with the energy distribution
of a quantum battery \cite{11}. Quantum speed limits for observables relate
the rate of change of an expectation value to the fluctuations of the
observable and the quantum Fisher information of the evolving state \cite%
{12,13,14,15}. Quantum velocity limits extend this framework to multiple
observables, revealing how correlations and conservation laws constrain
their simultaneous evolution \cite{16}. In quantum metrology, quantum
Bhattacharyya bounds incorporate higher-order derivatives of
parameter-dependent states into a hierarchy of information matrices \cite%
{17,18,19}. These developments motivate the investigation of joint
constraints on successive time derivatives of a single observable's
expectation value, namely, the energy stored in a quantum battery.

In this Letter, we characterize the local charging waveform through
successive time derivatives of the stored energy and establish a hierarchy
of matrix and scalar bounds on these derivatives. A dynamical information
matrix constructed from the time derivatives of the reduced battery state
accounts for the correlations between different derivative orders. At second
order, the resulting bound determines the range of power ramps compatible
with a given instantaneous charging power. We further show that invariant
observables can tighten the bounds by removing contributions to the energy
variance that leave all waveform components unchanged.

We derive necessary and sufficient conditions for saturation of both bounds
and determine when additional energy derivatives strengthen the scalar
constraint. Using two exactly solvable models, we demonstrate that the
minimum derivative order required for scalar saturation depends on the
evolution of the reduced battery state and can vary during a single charging
process.

\textit{Waveform bounds.}---Throughout this work, we use natural units with $%
\hbar =1$ and introduce a characteristic angular frequency $\Omega $. The
physical time $t_{\text{ph}}$ and physical Hamiltonian $H_{\text{ph}}$ are
rescaled as $t=%
\Omega
t_{\text{ph}}$ and $H=\left. H_{\text{ph}}\right/ \Omega $, respectively.
After this rescaling, we suppress the dimensionless labels and take all time
derivatives with respect to the dimensionless time $t$. Consider a
finite-dimensional quantum battery with a time-independent Hamiltonian $%
H_{B} $ and reduced state $\rho \left( t\right) \equiv \rho _{B}\left(
t\right) .$ Choosing the ground-state energy to be zero, we write the stored
energy as $E_{B}\left( t\right) =$Tr$\left[ \rho \left( t\right) H_{B}\right]
$. The $n$th component of the local charging waveform is defined as%
\begin{equation}
J_{n}\left( t\right) \equiv \frac{d^{n}E_{B}\left( t\right) }{dt^{n}}=\text{%
Tr}\left[ \rho ^{\left( n\right) }\left( t\right) H_{B}\right] ,  \label{1}
\end{equation}%
where $\rho ^{\left( n\right) }\left( t\right) \equiv \left. d^{n}\rho
\left( t\right) \right/ dt^{n},$ $n=1,...,N.$ Then we collect the first $N$
energy derivatives in the waveform vector $\mathbf{J}_{B}^{\left( N\right)
}\left( t\right) =\left( J_{1}\left( t\right) ,...,J_{N}\left( t\right)
\right) ^{\text{T}},$ where T denotes transposition. Its first two
components are the instantaneous charging power $J_{1}\left( t\right)
=P\left( t\right) =\left. dE_{B}\left( t\right) \right/ dt$ and the power
ramp $J_{2}\left( t\right) =R\left( t\right) =\left. dP\left( t\right)
\right/ dt.$ To relate these energy derivatives to the dynamics of the
reduced battery state, we define $L^{\left( n\right) }$ as a Hermitian
solution, whenever one exists, of the Lyapunov equation \cite{17,18,19}

\begin{equation}
\rho ^{\left( n\right) }=\frac{1}{2}\left\{ \rho ,L^{\left( n\right)
}\right\} ,  \label{2}
\end{equation}%
where $\left\{ \cdot ,\cdot \right\} $ denotes the anticommutator. For $n=1,$
$L^{\left( 1\right) }$ is the symmetric logarithmic derivative (SLD)
operator of $\rho \left( t\right) $ with respect to time \cite{20,21}. For $%
n\geq 2$, we refer to $L^{\left( n\right) }$ as the SLD-like operator
associated with the $n$th time derivative of the state. For a full-rank
state, Eq. (\ref{2}) has a unique Hermitian solution \cite{22}. For a
rank-deficient state, a solution exists if and only if $\Pi _{0}\rho
^{\left( n\right) }\Pi _{0}=0$, where $\Pi _{0}$ projects onto the kernel of 
$\rho $. The derivation and the treatment of rank-deficient states are
provided in the Supplemental Material \cite{23}. For Hermitian operators, we
introduce the state-dependent inner product $\left\langle A,B\right\rangle
_{\rho }\equiv \left. \text{Tr}\left[ \rho \left\{ A,B\right\} \right]
\right/ 2$ and the associated norm $\left\Vert A\right\Vert _{\rho
}^{2}=\left\langle A,A\right\rangle _{\rho }.$ For rank-deficient states, we
identify operators $A$ and $B$ whenever $\left( A-B\right) \Pi _{\rho }$,
where $\Pi _{\rho }$ projects onto the support of $\rho $. Equation (\ref{2}%
) gives $J_{n}=\left\langle H_{B},L^{\left( n\right) }\right\rangle _{\rho }$%
. We define the dynamical information matrix $\mathcal{I}^{\left( N\right) }$
through its elements $\mathcal{I}_{mn}^{\left( N\right) }=\left\langle
L^{\left( m\right) },L^{\left( n\right) }\right\rangle _{\rho }.$ As a Gram
matrix, $\mathcal{I}^{\left( N\right) }$ is real, symmetric, and positive
semidefinite. Its diagonal elements are the squared norms of the individual
SLD-like operators, while its off-diagonal elements quantify their mutual
overlaps. For full-rank states, this matrix coincides with the quantum
Bhattacharyya information matrix for the parameter $t$ \cite{18,19}.
Conserved populations can contribute to the battery-energy variance even
when they remain unchanged throughout charging. To account for such
contributions, let $\Phi =\left\{ \Phi _{\mu }\right\} _{\mu =1}^{M}$ be an
orthonormal set of invariant observables \cite{16} satisfying $\left\langle
\Phi _{\mu },\Phi _{v}\right\rangle =\delta _{\mu v}$ and $\left\langle \Phi
_{\mu },L^{\left( n\right) }\right\rangle _{\rho }=0$ for every derivative
order included in the bound. Removing the projections of $H_{B}$ onto these
observables gives%
\begin{equation}
H_{B}^{\perp }=H_{B}-\sum\limits_{\mu =1}^{M}\left\langle H_{B},\Phi _{\mu
}\right\rangle \Phi _{\mu }.  \label{3}
\end{equation}%
We define the effective battery-energy fluctuation as $D_{B}^{\text{eff}%
}\equiv \left\Vert H_{B}^{\perp }\right\Vert _{\rho }^{2}$. When the span of
the invariant observables contains the battery identity operator $I_{B}$, we
have $D_{B}^{\text{eff}}\leq \left( \Delta H_{B}\right) ^{2}$, where $\left(
\Delta H_{B}\right) ^{2}=$Tr$\left( \rho H_{B}^{2}\right) -E_{B}^{2}.$ With
the identity alone, equality holds. Since the invariant observables are
orthogonal to every included $L^{\left( n\right) }$, subtracting their
projections leaves all waveform components unchanged, giving $%
J_{n}=\left\langle H_{B}^{\perp },L^{\left( n\right) }\right\rangle _{\rho
}. $ For any real vector $u=(u_{1},...,u_{N})\in R^{N}$, define $%
L_{u}=\sum_{n=1}^{N}u_{n}L^{(n)}$. Applying the Cauchy--Schwarz inequality
to $H_{B}^{\perp }$ and $L_{u}$ yields $\left( u^{\text{T}}\mathbf{J}%
_{B}^{\left( N\right) }\right) ^{2}=\left\langle H_{B}^{\perp
},L_{u}\right\rangle _{\rho }^{2}\leq D_{B}^{\text{eff}}u^{\text{T}}\mathcal{%
I}^{\left( N\right) }u.$ Since this inequality holds for every $u$, it is
equivalent to the matrix bound 
\begin{equation}
\mathbf{J}_{B}^{\left( N\right) }\left( \mathbf{J}_{B}^{\left( N\right)
}\right) ^{\text{T}}\preceq D_{B}^{\text{eff}}\mathcal{I}^{(N)},  \label{4}
\end{equation}%
where $X\preceq Y$ means that the matrix $Y-X$ is positive semidefinite.
Equation (\ref{4}) simultaneously constrains all real linear combinations of
the first $N$ energy derivatives. For an invertible information matrix,
choosing $u_{\ast }=(\mathcal{I}^{(N)})^{-1}\mathbf{J}_{B}^{(N)}$ in the
preceding quadratic inequality gives the scalar bound%
\begin{equation}
\left( \mathbf{J}_{B}^{\left( N\right) }\right) ^{\text{T}}\left( \mathcal{I}%
^{(N)}\right) ^{-1}\mathbf{J}_{B}^{\left( N\right) }\leq D_{B}^{\text{eff}}.
\label{5}
\end{equation}%
For a singular information matrix, the inverse is replaced by the
Moore--Penrose pseudoinverse \cite{26,27}, denoted by $(\mathcal{I}%
^{(N)})^{+}$. We use $W_{N}[\Phi ]\equiv \left( \mathbf{J}_{B}^{(N)}\right)
^{T}\left( \mathcal{I}^{(N)}\right) ^{+}\mathbf{J}_{B}^{(N)}$ to denote the
left-hand side of the scalar bound in both cases. When $\mathcal{I}^{(N)}$
is singular, equivalence between the matrix and scalar bounds additionally
requires $\mathbf{J}_{B}^{(N)}\in \mathrm{Ran}\,\mathcal{I}^{(N)}$ \cite{28}%
. This condition holds automatically for the waveform defined in Eq.~(\ref{1}%
), since $u\in \ker \mathcal{I}^{(N)}$ implies $\Vert L_{u}\Vert _{\rho }=0$
and consequently $u^{T}\mathbf{J}_{B}^{(N)}=0$. Equations~(\ref{4}) and~(\ref%
{5}) share the algebraic structure of the single-observable bounds for
multiple parameters developed in Ref.~\cite{16}. Here, the successive
derivatives of a single time-dependent state determine the information
matrix and impose joint constraints on the charging waveform. For $\mathcal{I%
}^{(N)}\succ 0$ and $D_{B}^{\mathrm{eff}}>0$, Eq.~(\ref{5}) confines the
waveform vector to an ellipsoid whose principal axes are determined by the
eigenvectors of $\mathcal{I}^{(N)}$. The corresponding semiaxis lengths are $%
\sqrt{D_{B}^{\mathrm{eff}}\lambda _{i}}$, where $\lambda _{i}$ are the
eigenvalues of $\mathcal{I}^{(N)}$. The saturation conditions follow from
equality in the Cauchy--Schwarz inequality. For $D_{B}^{\mathrm{eff}}>0$,
Eq.~(\ref{4}) is saturated along a fixed real direction $u$ if and only if $%
L_{u}\Pi _{\rho }=\left( \left. u^{\text{T}}\mathbf{J}_{B}^{(N)}\right/
D_{B}^{\mathrm{eff}}\right) H_{B}^{\perp }\Pi _{\rho }.$ The two matrices in
Eq.~(\ref{4}) are equal if and only if this condition holds for every $u$,
or equivalently, if $L^{(n)}\Pi _{\rho }=(J_{n}/D_{B}^{\mathrm{eff}%
})H_{B}^{\perp }\Pi _{\rho }$ for all $n=1,\ldots ,N$. Complete matrix
equality therefore requires $\mathrm{rank}\,\mathcal{I}^{(N)}\leq 1$. This
rank condition alone is insufficient because the common operator direction
must also be aligned with $H_{B}^{\perp }$ on the support of $\rho $. The
scalar bound in Eq.~(\ref{5}) is saturated if and only if a real linear
combination of the first $N$ SLD-like operators reproduces $H_{B}^{\perp }$
on the support of $\rho $. For a full-rank state and an invertible
information matrix, this condition reads%
\begin{equation}
H_{B}^{\perp }=\sum\limits_{m,n=1}^{N}L^{(m)}\left( \left( \mathcal{I}%
^{(N)}\right) ^{-1}\right) _{mn}\left( \mathbf{J}_{B}^{\left( N\right)
}\right) _{n}.  \label{6}
\end{equation}%
More generally, the necessary and sufficient condition is%
\begin{equation}
\left[ H_{B}^{\perp }-\sum\limits_{n=1}^{N}\left[ \left( I^{(N)}\right) ^{+}%
\mathbf{J}_{B}^{\left( N\right) }\right] _{n}L^{\left( n\right) }\right] \Pi
_{\rho }=0.  \label{7}
\end{equation}%
Thus, the charging power and its ramp can jointly saturate the second-order
scalar bound even when their corresponding SLD-like operators are linearly
independent, in which case complete matrix equality is impossible. The
proofs and degenerate cases are provided in the Supplemental Material \cite%
{23}. At first order, Eq.~(\ref{5}) gives $|P|\leq \sqrt{D_{B}^{\mathrm{eff}}%
\mathcal{I}_{11}^{(1)}}$, where $\mathcal{I}_{11}^{(1)}$ is the quantum
Fisher information of the reduced battery state with respect to time. With
only the identity operator as an invariant, this reduces to the observable
speed limit $|P|\leq \Delta H_{B}\sqrt{\mathcal{I}_{11}^{(1)}}$ \cite{13}.
The Fisher information associated with measurements of the battery energy,
used in earlier charging-power bounds \cite{11}, can be smaller than the
quantum Fisher information of the reduced state \cite{21}. At second order,
we write $I_{mn}\equiv \mathcal{I}_{mn}^{(2)}$, with $I_{11}=\mathcal{I}%
_{11}^{(1)}$. For $\mathcal{I}^{(2)}\succ 0$, Eq.~(\ref{5}) can be expressed
in Schur complement form as 
\begin{equation}
\frac{P^{2}}{I_{11}}+\frac{R_{\text{res}}^{2}}{I_{2|1}}\leq D_{B}^{\text{eff}%
},  \label{8}
\end{equation}%
where $R_{\text{res}}\equiv R-(I_{12}/I_{11})P$ is the residual power ramp
and $I_{2|1}\equiv I_{22}-I_{12}^{2}/I_{11}$ is the conditional information.
The latter is the squared norm of the component of $L^{(2)}$ orthogonal to $%
L^{(1)}$. The first term in Eq.~(\ref{8}) is determined by the instantaneous
power, while the second quantifies the additional contribution from the
residual ramp. Solving Eq.~(\ref{8}) for the residual ramp gives%
\begin{equation}
\left\vert R_{\text{res}}\right\vert \leq \sqrt{I_{2|1}\left( D_{B}^{\text{%
eff}}-\frac{P^{2}}{I_{11}}\right) }.  \label{9}
\end{equation}%
At fixed $D_{B}^{\mathrm{eff}}$ and $\mathcal{I}^{(2)}\succ 0$, the interval
of power ramps permitted by Eq.~(\ref{9}) narrows as $|P|$ approaches its
first-order bound. When the first-order bound is saturated, the ramp is
uniquely determined by the power through $R=(I_{12}/I_{11})P$. For $I_{11}>0$%
, Eq.~(\ref{9}) remains valid when $I_{2|1}=0$. In this case, applying Eq.~(%
\ref{4}) along $u=(-I_{12}/I_{11},1)^{\text{T}}$ gives $R_{\mathrm{res}}=0$,
so $R=(I_{12}/I_{11})P$ and $W_{2}=W_{1}$. The quotient in Eq.~(\ref{8}) is
undefined in this case. If $I_{11}=0$, Eq.~(\ref{4}) directly gives $P=0$
and $R^{2}\leq D_{B}^{\mathrm{eff}}I_{22}$. When $I_{12}=0$ and $%
I_{11},I_{22}>0$, the first- and second-order operators are orthogonal, and
Eq.~(\ref{8}) reduces to 
\begin{equation}
\frac{P^{2}}{I_{11}}+\frac{R^{2}}{I_{22}}\leq D_{B}^{\text{eff}}.  \label{10}
\end{equation}%
In this case, the magnitude of the power ramp must approach zero as the
instantaneous power approaches its first-order bound at fixed information
and effective energy fluctuation. The waveform bounds admit two
complementary refinements. First, including additional energy derivatives
cannot weaken the scalar constraint. At a fixed time, let the invariant
observables in $\Phi $ be orthogonal to all derivative operators through
order $N^{\prime }$. For $N^{\prime }\geq N$, we obtain 
\begin{equation}
W_{N}\left[ \Phi \right] \leq W_{N^{\prime }}\left[ \Phi \right] \leq D_{B}^{%
\text{eff}}\left[ \Phi \right] .  \label{11}
\end{equation}%
For example, when $\mathcal{I}^{(2)}\succ 0$, Eq.~(\ref{8}) gives $%
W_{2}-W_{1}=R_{\mathrm{res}}^{2}/I_{2|1}$. Including the power ramp
therefore strictly increases the left-hand side of the scalar bound whenever 
$R_{\mathrm{res}}\neq 0$. Furthermore, additional invariant observables can
reduce the effective energy fluctuation \cite{16}. For fixed derivative
orders, let $\Phi ^{\prime }=\Phi \cup \{\Psi \}$, where $\Psi $ is a
Hermitian observable of unit norm orthogonal to every $\Phi _{\mu }$ and
every included $L^{(n)}$. Incorporating $\Psi $ leaves the waveform vector
and information matrix unchanged and reduces the effective fluctuation by $%
|\langle H_{B},\Psi \rangle _{\rho }|^{2}$. It follows that 
\begin{eqnarray}
W_{N}\left[ \Phi \right] &=&W_{N}\left[ \Phi ^{\prime }\right]  \notag \\
&\leq &D_{B}^{\text{eff}}\left[ \Phi ^{\prime }\right]  \notag \\
&\leq &D_{B}^{\text{eff}}\left[ \Phi \right] .  \label{12}
\end{eqnarray}%
Higher-order energy derivatives and additional invariant observables thus
tighten the scalar bound by increasing its left-hand side and decreasing its
right-hand side, respectively, whenever the corresponding corrections are
nonzero. Both refinements leave the underlying charging dynamics unchanged.

\textit{Two-level battery.}---We first consider the resonant
charger--battery model of Andolina et al. \cite{29}, in which an excitation
is exchanged between a qubit charger $A$ and a qubit battery $B$. For this
example, we choose the characteristic frequency to be the physical exchange
coupling, $\Omega =g_{\text{ph}}$. Accordingly, $t=g_{\text{ph}}t_{\text{ph}%
} $, $H=\left. H_{\text{ph}}\right/ g_{\text{ph}}$, and $\omega _{0}=\left.
\omega _{0,\text{ph}}\right/ g_{\text{ph}}$, where $\omega _{0,\text{ph}}$
is the common physical transition frequency. The dimensionless Hamiltonian
during charging is%
\begin{eqnarray}
H &=&H_{A}+H_{B}+H_{I},  \notag \\
H_{S} &=&\omega _{0}\left\vert 1\right\rangle _{S}\left\langle 1\right\vert ,%
\text{ }S=A,B,  \notag \\
H_{I} &=&\sigma _{-}^{A}\sigma _{+}^{B}+\sigma _{+}^{A}\sigma _{-}^{B}.
\label{13}
\end{eqnarray}%
Here, $H$ is the total charger--battery Hamiltonian, while $H_{A}$ and $%
H_{B} $ describe the charger and battery, respectively, with dimensionless
level spacing $\omega _{0}$ and zero ground-state energy. The interaction
Hamiltonian $H_{I}$ exchanges an excitation between the two systems: its
first term transfers the excitation from the charger to the battery, and its
second term describes the reverse process. The operators $\sigma
_{+}^{S}=\left\vert 1\right\rangle _{S}\left\langle 0\right\vert $ and $%
\sigma _{-}^{S}=\left( \sigma _{+}^{S}\right) ^{\dagger }$ raise and lower
the excitation of subsystem $S$. Since $[H_{A}+H_{B},H_{I}]=0$, the energy
gained by the battery is supplied entirely by the charger. Initially, the
charger is excited and the battery is empty, $\left\vert \Psi \left(
0\right) \right\rangle _{AB}=\left\vert 1\right\rangle _{A}\left\vert
0\right\rangle _{B}$. Their subsequent evolution gives%
\begin{eqnarray}
\left\vert \Psi \left( t\right) \right\rangle _{AB} &=&e^{-i\omega
_{0}t}[\cos t\left\vert 1\right\rangle _{A}\left\vert 0\right\rangle
_{B}-i\sin t\left\vert 0\right\rangle _{A}\left\vert 1\right\rangle _{B}], 
\notag \\
\rho _{B}\left( t\right) &=&\text{Tr}_{A}\left\vert \Psi \left( t\right)
\right\rangle _{AB}\left\langle \Psi \left( t\right) \right\vert =\left( 
\begin{array}{cc}
\cos ^{2}t & 0 \\ 
0 & \sin ^{2}t%
\end{array}%
\right) ,  \label{14}
\end{eqnarray}%
where the reduced state is expressed in the ordered basis $\left\{
\left\vert 0\right\rangle _{B},\left\vert 1\right\rangle _{B}\right\} $.
During the first charging stroke, $0\leq t\leq \pi /2$, the battery evolves
from its ground state to its excited state. Its reduced state is full rank
throughout the interior of this interval, with mixedness arising from
entanglement with the charger rather than environmental dissipation. For the
reduced state in Eq. (\ref{14}), the stored battery energy $E_{B}\left(
t\right) $, instantaneous charging power $P\left( t\right) $, and power ramp 
$R\left( t\right) $ are

\begin{eqnarray}
E_{B}\left( t\right) &=&\text{Tr}\left[ \rho _{B}\left( t\right) H_{B}\right]
=\omega _{0}\sin ^{2}t,\text{ }  \notag \\
P\left( t\right) &=&\frac{dE_{B}\left( t\right) }{dt}=\omega _{0}\sin \left(
2t\right) ,\text{ }  \notag \\
R\left( t\right) &=&\frac{dP\left( t\right) }{dt}=2\omega _{0}\cos \left(
2t\right) ,  \label{15}
\end{eqnarray}%
The stored energy increases monotonically over $0\leq t\leq \pi /2$. The
charging power is positive for $0<t<\pi /2$ and vanishes at both endpoints.
At $t=\pi /4$, the power reaches its maximum $P_{\max }=\omega _{0}$, where
the ramp changes sign from positive to negative. The diagonal form of $\rho
_{B}(t)$ determines the saturation properties of this protocol. Since the
two populations sum to unity, every change in the excited-state population
is accompanied by an equal and opposite change in the ground-state
population. For $0<t<\pi /2$, Eq.~(\ref{2}) gives the SLD operator%
\begin{equation}
L^{\left( 1\right) }=-2\tan t\left\vert 0\right\rangle \left\langle
0\right\vert +2\cot t\left\vert 1\right\rangle \left\langle 1\right\vert .
\label{16}
\end{equation}%
The second-order SLD-like operator and the invariant-reduced battery
Hamiltonian satisfy%
\begin{eqnarray}
L^{\left( 2\right) } &=&2\cot \left( 2t\right) L^{\left( 1\right) },  \notag
\\
H_{B}^{\perp } &=&\frac{\omega _{0}\sin \left( 2t\right) }{4}L^{\left(
1\right) },  \label{17}
\end{eqnarray}%
where $H_{B}^{\perp }=H_{B}-E_{B}\left( t\right) I_{B}.$ The off-diagonal
invariant observables have zero overlap with $H_{B}$, so including them
leaves the effective energy fluctuation equal to the ordinary energy
variance. The second-order dynamical information matrix and the effective
energy fluctuation are therefore 
\begin{eqnarray}
\mathcal{I}^{(2)} &=&\left( 
\begin{array}{cc}
4 & 8\cot \left( 2t\right) \\ 
8\cot \left( 2t\right) & 16\cot ^{2}\left( 2t\right)%
\end{array}%
\right) ,  \notag \\
D_{B}^{\text{eff}} &=&\frac{\omega _{0}^{2}}{4}\sin ^{2}\left( 2t\right) .
\label{18}
\end{eqnarray}%
Although the reduced battery state is full rank, the information matrix has
rank one throughout the open charging interval. This remains true at $t=\pi
/4$, where $L^{(2)}=0$ and $L^{(1)}\neq 0$. Equation~(\ref{17}) further
shows that $H_{B}^{\perp }$ and both derivative operators are proportional
to $L^{(1)}$. The matrix and scalar bounds are consequently saturated,

\begin{eqnarray}
\mathbf{J}_{B}^{\left( 2\right) }\left( \mathbf{J}_{B}^{\left( 2\right)
}\right) ^{\text{T}} &=&D_{B}^{\text{eff}}\mathcal{I}^{(2)},  \notag \\
\left( \mathbf{J}_{B}^{\left( 2\right) }\right) ^{\text{T}}\left( \mathcal{I}%
^{(2)}\right) ^{+}\mathbf{J}_{B}^{\left( 2\right) } &=&D_{B}^{\text{eff}},
\label{19}
\end{eqnarray}%
with $\mathbf{J}_{B}^{\left( 2\right) }=\left( P,R\right) ^{\text{T}}.$ The
first-order power bound is already saturated throughout this interval, since 
$P^{2}/I_{11}=D_{B}^{\mathrm{eff}}$. Including the power ramp leaves the
scalar bound unchanged because $L^{(2)}$ is proportional to $L^{(1)}$. The
vanishing conditional information, $I_{2|1}=0$, further imposes the exact
relation $R=2\cot (2t)P$ at each interior time. Eliminating time from Eq.~(%
\ref{15}) yields

\begin{equation}
\frac{P^{2}}{\omega _{0}^{2}}+\frac{R^{2}}{4\omega _{0}^{2}}=1.  \label{20}
\end{equation}%
As shown in Fig. 1, the first charging stroke traces the upper half of this
ellipse in the $(R/\omega _{0},P/\omega _{0})$ plane. At any power between
zero and its maximum, the sign of the ramp distinguishes the
increasing-power stage from the decreasing-power stage. The ellipse collects
the values of $P$ and $R$ at different times, while the rank-one information
matrix imposes the linear relation $R=2\cot (2t)P$ at each fixed interior
time. At the pure-state endpoints, the second-order Lyapunov equation has no
finite solution, so the endpoint coordinates are understood as limits along
the charging trajectory. The Supplemental Material provides the explicit
SLD-like operators and establishes saturation of both bounds at every finite
derivative order throughout $0<t<\pi /2$ \cite{23}. 
\begin{figure}[tbp]
\label{Fig1} \centering\includegraphics[width=1.0\columnwidth]{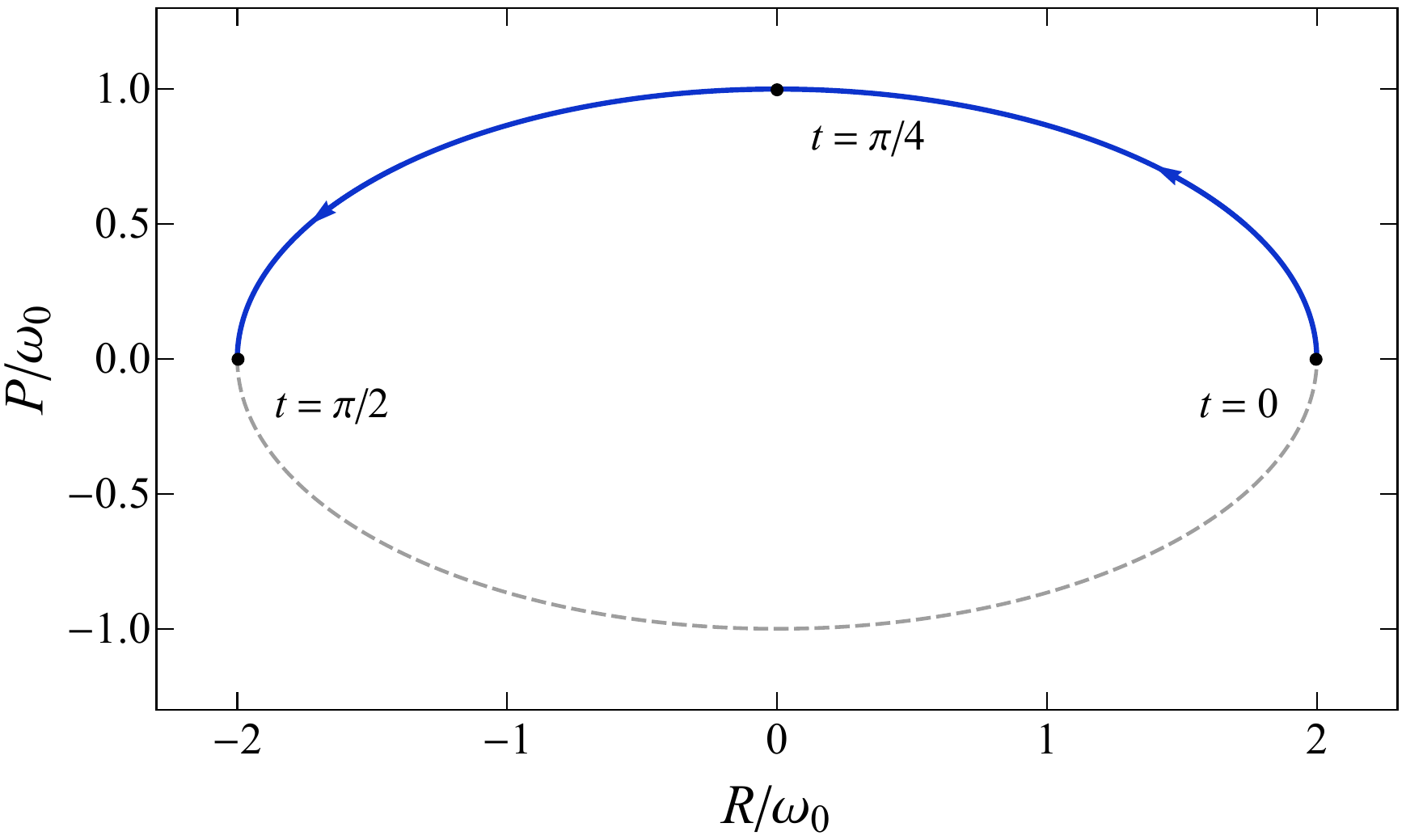}%
\newline
\caption{{}(Color online) Charging power and power ramp of the two-level
battery. The upper half of the ellipse shows the normalized instantaneous
charging power $P/\protect\omega _{0}$ as a function of the normalized power
ramp $R/\protect\omega _{0}$ during the first charging stroke. Arrows
indicate increasing dimensionless time, and the marked points correspond to $%
t=0$, $\protect\pi /4$, and $\protect\pi /2$. Equal powers on either side of
the maximum correspond to opposite ramps. The endpoint coordinates are
understood as limits along the charging trajectory. The lower half of the
ellipse is shown as a geometric guide.}
\end{figure}
\ \ \ \ 

\textit{Three-level battery with a dark state.}---We next consider a
three-level charger $A$ coupled to a three-level battery $B$. The charger
has equally spaced levels $\left\vert 0\right\rangle _{A}$, $\left\vert
1\right\rangle _{A}$, and $\left\vert 2\right\rangle _{A}$, with physical
energies $0$, $\omega _{0,\text{ph}}$, and 2$\omega _{0,\text{ph}}$,
respectively. The battery has two degenerate ground states, $\left\vert
G\right\rangle _{B}$ and $\left\vert D\right\rangle _{B}$, with zero energy,
and an excited state $\left\vert E\right\rangle _{B}$ with energy $\omega
_{0,\text{ph}}$. Energy exchange occurs through the transition between $%
\left\vert G\right\rangle _{B}$ and $\left\vert E\right\rangle _{B}$,
whereas $\left\vert D\right\rangle _{B}$ is uncoupled and therefore remains
dark. Let $g_{1,\text{ph}}$ and $g_{2,\text{ph}}$ denote the real coupling
strengths of the two resonant exchange channels. Following the dimensionless
convention introduced above, we write $t=\Omega t_{\text{ph}}$, $H=\left. H_{%
\text{ph}}\right/ \Omega $, $\omega _{0}=\left. \omega _{0,\text{ph}}\right/
\Omega $, and $\kappa _{j}=\left. g_{j,\text{ph}}\right/ \Omega $, with $%
j=1,2$. The dimensionless Hamiltonian during charging process is%
\begin{eqnarray}
H &=&H_{A}+H_{B}+H_{I},  \notag \\
H_{A} &=&\omega _{0}\left( \left\vert 1\right\rangle _{A}\left\langle
1\right\vert +2\left\vert 2\right\rangle _{A}\left\langle 2\right\vert
\right) ,  \notag \\
H_{B} &=&\omega _{0}\Pi _{E},  \notag \\
H_{I} &=&\kappa _{1}\left( \left\vert 0,E\right\rangle \left\langle
1,G\right\vert +\left\vert 1,G\right\rangle \left\langle 0,E\right\vert
\right)  \notag \\
&&+\kappa _{2}\left( \left\vert 1,E\right\rangle \left\langle 2,G\right\vert
+\left\vert 2,G\right\rangle \left\langle 1,E\right\vert \right) ,
\label{21}
\end{eqnarray}%
where $\Pi _{j}=\left\vert j\right\rangle _{B}\left\langle j\right\vert ,$
with $j=D,G,E,$ and $\left\vert a,b\right\rangle =\left\vert a\right\rangle
_{A}\otimes \left\vert b\right\rangle _{B}.$ Identity operators on the other
subsystem are implicit. Here, $H$ is the total charger--battery Hamiltonian, 
$H_{A}$ and $H_{B}$ are the free Hamiltonians of the charger and battery,
respectively, and $H_{I}$ describes their interaction. The first term in $%
H_{I}$ excites the battery through the charger transition $\left\vert
1\right\rangle _{A}\longrightarrow \left\vert 0\right\rangle _{A}$, while
the second excites the same battery transition through $\left\vert
2\right\rangle _{A}\longrightarrow \left\vert 1\right\rangle _{A}$. Their
Hermitian conjugates describe the reverse transfers. Since $\left[
H_{A}+H_{B},H_{I}\right] =0$, the energy gained by the battery is supplied
entirely by the charger. The absence of any coupling to $\left\vert
D\right\rangle _{B}$ also ensures that its population remains constant.
Initially, the charger is prepared in $\left\vert \psi _{A}\right\rangle
=\sum\nolimits_{k=0}^{2}\gamma _{k}\left\vert k\right\rangle _{A}$, with $%
\sum\nolimits_{k}\left\vert \gamma _{k}\right\vert ^{2}=1$, and the battery
is in the zero-energy mixture $\rho _{B}=q\Pi _{D}+s\Pi _{G}$, where $0<q<1$
and $s=1-q$. Thus, $q$ is the population trapped in the dark state, while $s$
is the fraction that can participate in charging. Starting from the product
state $\rho _{AB}\left( 0\right) =\left\vert \psi _{A}\right\rangle
\left\langle \psi _{A}\right\vert \otimes \rho _{B}$, the reduced battery
state in the ordered basis $\left\{ \left\vert D\right\rangle
_{B},\left\vert E\right\rangle _{B},\left\vert G\right\rangle _{B}\right\} $
is%
\begin{eqnarray}
\rho _{B}\left( t\right) &=&\left( 
\begin{array}{ccc}
q & 0 & 0 \\ 
0 & sp\left( t\right) & s\chi \left( t\right) \\ 
0 & s\chi ^{\ast }\left( t\right) & s\left[ 1-p\left( t\right) \right]%
\end{array}%
\right)  \notag \\
&=&\left[ q\right] \oplus s\rho _{a}\left( t\right) ,  \label{22}
\end{eqnarray}%
where 
\begin{eqnarray}
p\left( t\right) &=&\left\vert \gamma _{1}\right\vert ^{2}\sin ^{2}\left(
\kappa _{1}t\right) +\left\vert \gamma _{2}\right\vert ^{2}\sin ^{2}\left(
\kappa _{2}t\right) ,  \notag \\
\chi \left( t\right) &=&-ie^{-i\omega _{0}t}\left[ \gamma _{1}\gamma
_{0}^{\ast }\sin \left( \kappa _{1}t\right) +\gamma _{2}\gamma _{1}^{\ast
}\sin \left( \kappa _{2}t\right) \cos \left( \kappa _{1}t\right) \right] , 
\notag \\
\rho _{a}\left( t\right) &=&\left( 
\begin{array}{cc}
p\left( t\right) & \chi \left( t\right) \\ 
\chi ^{\ast }\left( t\right) & 1-p\left( t\right)%
\end{array}%
\right) .  \label{23}
\end{eqnarray}%
Here, $[q]$ denotes the one-dimensional block associated with the dark
state, and $\rho _{a}(t)$ is the normalized density matrix on the active
subspace spanned by $|E\rangle _{B}$ and $|G\rangle _{B}$, expressed in that
order. Since the total population in this subspace is $s$, the excited-state
population of the battery is $sp(t)$, and the coherence between $|E\rangle
_{B}$ and $|G\rangle _{B}$ is $s\chi (t)$. The reduced battery dynamics can
therefore involve simultaneous changes in the populations and coherence. The
identity operator and the conserved dark-state projector provide the
orthonormal invariant observables $\Phi _{1}=I_{B}$ and $\Phi _{2}=(\Pi
_{D}-qI_{B})/\sqrt{qs}$. Removing the projections of $H_{B}$ onto these two
observables gives the invariant-reduced battery Hamiltonian $H_{B}^{\perp }$
and the effective energy fluctuation $D_{B}^{\mathrm{eff}}$,

\begin{eqnarray}
H_{B}^{\perp } &=&\omega _{0}\left[ \left( 1-p\left( t\right) \right) \Pi
_{E}-p\left( t\right) \Pi _{G}\right] ,  \notag \\
D_{B}^{\text{eff}} &=&s\omega _{0}^{2}p\left( t\right) \left[ 1-p\left(
t\right) \right] .  \label{24}
\end{eqnarray}%
The difference between the ordinary energy variance and the effective
fluctuation is $(\Delta H_{B})^{2}-D_{B}^{\mathrm{eff}}=qs\omega
_{0}^{2}p^{2}(t)$. This contribution arises from the difference between the
zero energy of the dark state and the mean energy $\omega _{0}p(t)$ of the
normalized active state $\rho _{a}(t)$. Since their respective probabilities 
$q$ and $s$ remain constant, accounting for the dark-state invariant removes
this contribution from the bound without changing any energy derivative. The
reduction is strictly positive whenever $p(t)>0$. To evaluate the dynamical
information matrix, we introduce the Bloch vector $\boldsymbol{r}=(2\mathrm{%
Re}\,\chi ,-2\mathrm{Im}\,\chi ,2p-1)^{T}$ of $\rho _{a}(t)$ \cite{19,30}.
Its first two components describe the coherence, and its third component
gives the population difference between the two active levels. For a
full-rank $\rho _{a}(t)$, the condition $1-|\boldsymbol{r}%
|^{2}=4[p(1-p)-|\chi |^{2}]>0$ holds, and the information matrix takes the
form%
\begin{equation}
\mathcal{I}_{mn}^{(N)}=s\left[ \mathbf{r}^{\left( m\right) }\cdot \mathbf{r}%
^{\left( n\right) }+\frac{\left( \mathbf{r\cdot r}^{\left( m\right) }\right)
\left( \mathbf{r\cdot r}^{\left( n\right) }\right) }{1-\left\vert \mathbf{r}%
\right\vert ^{2}}\right] ,  \label{25}
\end{equation}%
where $\mathbf{r}^{\left( n\right) }=\left. d^{n}\mathbf{r}\right/ dt^{n}$
and $m,n=1,...,N.$ For the reduced state in Eq. (\ref{22}), the stored
battery energy $E_{B}\left( t\right) $, instantaneous charging power $%
P\left( t\right) $, and power ramp $R\left( t\right) $ are%
\begin{eqnarray}
E_{B}\left( t\right) &=&s\omega _{0}\left[ \left\vert \gamma _{1}\right\vert
^{2}\sin ^{2}\left( \kappa _{1}t\right) +\left\vert \gamma _{2}\right\vert
^{2}\sin ^{2}\left( \kappa _{2}t\right) \right] ,  \notag \\
P\left( t\right) &=&s\omega _{0}\left[ \left\vert \gamma _{1}\right\vert
^{2}\kappa _{1}\sin \left( 2\kappa _{1}t\right) +\left\vert \gamma
_{2}\right\vert ^{2}\kappa _{2}\sin \left( 2\kappa _{2}t\right) \right] , 
\notag \\
R\left( t\right) &=&2s\omega _{0}\left[ \left\vert \gamma _{1}\right\vert
^{2}\kappa _{1}^{2}\cos \left( 2\kappa _{1}t\right) +\left\vert \gamma
_{2}\right\vert ^{2}\kappa _{2}^{2}\cos \left( 2\kappa _{2}t\right) \right] .
\label{26}
\end{eqnarray}

\begin{figure}[tbp]
\label{Fig2} \centering\includegraphics[width=1.0\columnwidth]{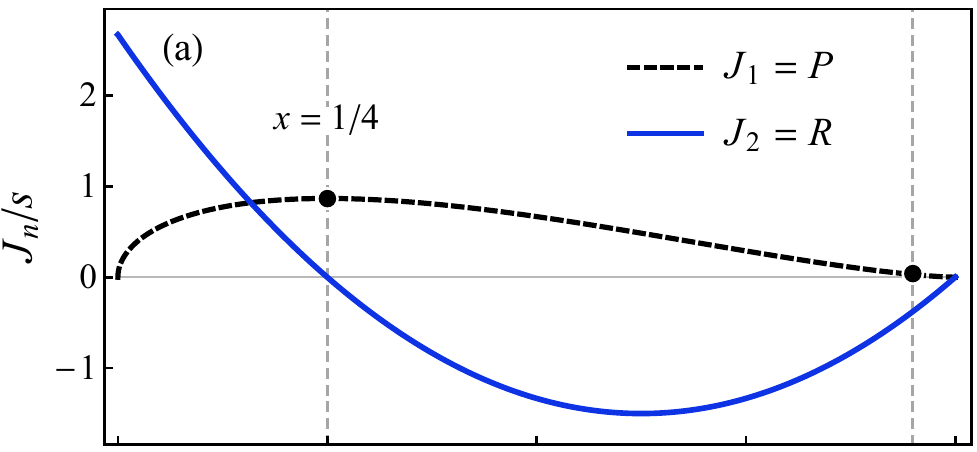}%
\newline
\includegraphics[width=1.0\columnwidth]{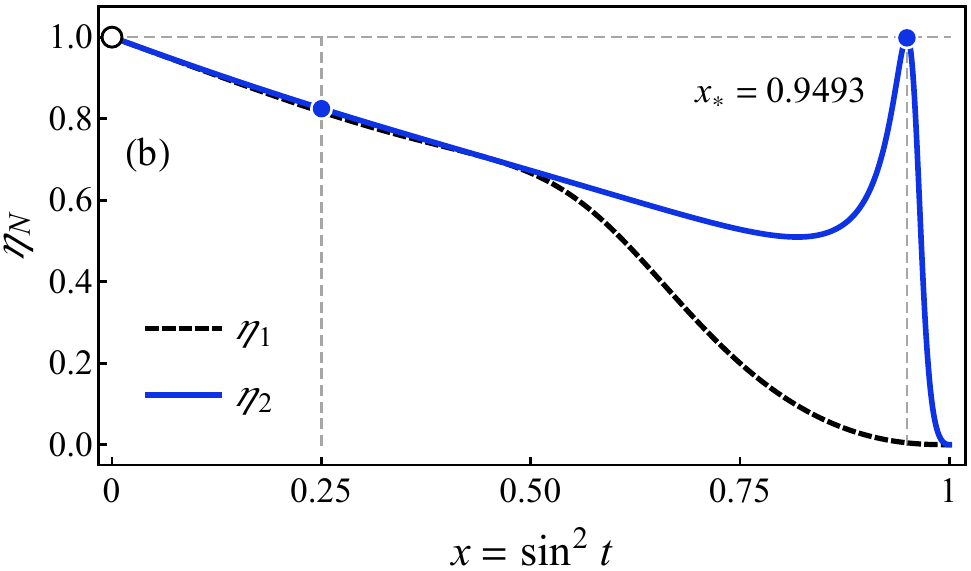}\newline
\caption{{}(Color online) Charging waveform and scalar saturation ratios for
the three-level battery with a dark state. (a) Instantaneous charging power $%
P/s$ and power ramp $R/s$, normalized by the population $s=1-q$ available
for charging. (b) First- and second-order saturation ratios $\protect\eta %
_{1}$ and $\protect\eta _{2}$ defined in Eq. (27). Both panels are plotted
against $x=\sin ^{2}t$ for $0\leq t\leq \protect\pi /2$. The vertical dashed
lines mark the power maximum at $x=1/4$ and second-order scalar saturation
at $x_{\ast }\simeq 0.9493$. Filled circles indicate the corresponding
values of $P/s$ in (a) and $\protect\eta _{2}$ in (b). The open circle in
(b) denotes the common limit $\protect\eta _{1},\protect\eta _{2}\rightarrow
1$ as $x\rightarrow 0^{+}$, since both ratios are undefined at $x=0$. The
parameters are $\protect\omega _{0}=1$, $\protect\kappa _{1}=1,$ $\protect%
\kappa _{2}=2$, and $\left( \protect\gamma _{0},\protect\gamma _{1},\protect%
\gamma _{2}\right) =\left. \left( 1,2,1\right) \right/ \protect\sqrt{6}$.}
\end{figure}
The terms weighted by $\left\vert \gamma _{1}\right\vert ^{2}$ and $%
\left\vert \gamma _{2}\right\vert ^{2}$ correspond to the exchange processes 
$\left\vert 1,G\right\rangle \leftrightarrow \left\vert 0,E\right\rangle $
and $\left\vert 2,G\right\rangle \leftrightarrow \left\vert 1,E\right\rangle 
$, respectively. These expressions depend on the initial charger amplitudes
only through their populations. Consequently, for fixed couplings and
initial populations, changing the relative phases of the amplitudes leaves
the stored energy, charging power, and power ramp unchanged. The dynamical
information matrix in Eq. (\ref{25}), however, depends on both the
population $p\left( t\right) $ and the coherence $\chi \left( t\right) $,
together with their time derivatives. It therefore contains information
about the state evolution that is not specified by the stored-energy curve
alone. To quantify the degree of saturation for the scalar bound, we define
the corresponding saturation ratio%
\begin{equation}
\eta _{N}\left( t\right) =\frac{\left( \mathbf{J}_{B}^{\left( N\right)
}\left( t\right) \right) ^{\text{T}}\left( \mathcal{I}^{(N)}\left( t\right)
\right) ^{+}\mathbf{J}_{B}^{\left( N\right) }\left( t\right) }{D_{B}^{\text{%
eff}}\left( t\right) },  \label{27}
\end{equation}%
whenever $D_{B}^{\mathrm{eff}}(t)>0$ and the required SLD-like operators
exist. The scalar bound ensures $0\leq \eta _{N}\leq 1$, with $\eta _{N}=1$
corresponding to saturation. For $\mathcal{I}_{11}^{(1)}>0$, the first-order
ratio is $\eta _{1}=P^{2}/(D_{B}^{\mathrm{eff}}\mathcal{I}_{11}^{(1)})$. The
second-order ratio $\eta _{2}$ incorporates both the charging power and its
ramp through $\mathbf{J}_{B}^{(2)}=(P,R)^{T}$. Equation~(\ref{11})
guarantees that $\eta _{1}\leq \eta _{2}$. Figure~2 illustrates the charging
waveform and the corresponding saturation ratios for $\omega _{0}=1$, $%
\kappa _{1}=1$, $\kappa _{2}=2$, and $(\gamma _{0},\gamma _{1},\gamma
_{2})=(1,2,1)/\sqrt{6}$. We parametrize the first charging interval $0\leq
t\leq \pi /2$ by $x=\sin ^{2}t$. For these parameters, the stored energy
reduces to $E_{B}(t)=2s(1-\cos ^{4}t)/3$. Figure~2(a) shows the
instantaneous charging power $P/s$ and the power ramp $R/s$, normalized by
the population $s=1-q$ available for charging. The power remains positive
throughout $0<x<1$, while the ramp changes sign from positive to negative at 
$x=1/4$. Accordingly, the power reaches its maximum $P_{\max }=s\sqrt{3}/2$
at $t=\pi /6$ and subsequently decreases as the battery continues to
accumulate energy. Figure~2(b) shows the corresponding first- and
second-order saturation ratios. Both ratios are independent of the
dark-state population $q$ for $0<q<1$, since the waveform vector,
information matrix, and effective energy fluctuation are each proportional
to $s$, and their common dependence on $s$ cancels in Eq.~(\ref{27}).
Throughout the open charging interval, the reduced battery state is full
rank and $\mathcal{I}^{(2)}$ is positive definite, establishing the linear
independence of the first- and second-order SLD-like operators. The
first-order bound in Eq.~(\ref{5}) remains unsaturated throughout this
interval, while the second-order scalar bound is saturated when%
\begin{equation}
4x^{4}-26x^{3}+48x^{2}-54x+27=0.  \label{28}
\end{equation}%
Equation~(\ref{28}) has a unique root $x_{\ast }\simeq 0.9493$ in $0<x<1$,
corresponding to $t_{\ast }=\arcsin \sqrt{x_{\ast }}\simeq 1.344$. At this
time, $\eta _{1}(t_{\ast })\simeq 4.534\times 10^{-3}$ and $\eta
_{2}(t_{\ast })=1$. According to Eq.~(\ref{7}), a real linear combination of 
$L^{(1)}$ and $L^{(2)}$ reproduces $H_{B}^{\perp }$ at $t_{\ast }$, whereas $%
L^{(1)}$ alone is insufficient. Including the power ramp is therefore
essential for scalar saturation at this time. Despite the saturation of the
second-order scalar bound at $t_{\ast }$, complete matrix equality remains
impossible throughout the open charging interval. The matrix $D_{B}^{\mathrm{%
eff}}\mathcal{I}^{(2)}$ has rank two, while $\mathbf{J}_{B}^{(2)}(\mathbf{J}%
_{B}^{(2)})^{T}$ has rank one, precluding equality of the two matrices in
Eq.~(\ref{4}). Comparing Figs.~2(a) and~2(b) reveals that maximum charging
power and saturation of the second-order scalar bound occur at different
times. At maximum power, $x=1/4$, the second-order saturation ratio is $\eta
_{2}\simeq 0.825$. By the time the second-order bound is saturated at $%
x_{\ast }$, the instantaneous power has fallen to $3.43\%$ of its maximum
value. At this point, the power ramp reaches the lower endpoint of the
interval permitted by Eq.~(\ref{9}). The charging power is therefore
decreasing at the largest rate allowed by the joint bound for the given
instantaneous power, effective energy fluctuation, and information matrix.
The distinction between the two first-order bounds is particularly relevant
in this model. An energy measurement yields only two possible outcomes, with
probabilities $sp(t)$ and $1-sp(t)$. The charging-power bound based on the
ordinary energy variance and the Fisher information of this binary
distribution \cite{11} is saturated throughout the open charging interval.
The first-order ratio $\eta _{1}$ instead measures saturation of Eq.~(\ref{5}%
), which incorporates the quantum Fisher information of the reduced battery
state and the conserved dark-state population. At $x=0$, the saturation
ratios are undefined because $D_{B}^{\mathrm{eff}}=0$, although both
approach unity as $x\rightarrow 0^{+}$. At $x=1$, both ratios vanish because 
$P=R=0$ and $D_{B}^{\mathrm{eff}}>0$. For the parameters of Fig.~2, the
third-order scalar bound is saturated throughout $0<t<\pi /2$ except at $%
t=\pi /3$, where the third-order SLD-like operator is a linear combination
of the first two. Including the fourth energy derivative restores saturation
at this exceptional time and at the final endpoint. Consequently, every
scalar bound of order $N\geq 4$ is saturated throughout $0<t\leq \pi /2$.
The minimum derivative order required for scalar saturation is therefore two
at $t=t_{\ast }$, four at $t=\pi /3$, and three at every other interior
time. Detailed derivations, higher-order saturation conditions, and the
analysis of the charging endpoints are provided in the Supplemental Material 
\cite{23}.

\section{Conclusions}

We have established a hierarchy of matrix and scalar bounds that jointly
constrain successive time derivatives of the energy stored in a quantum
battery. At second order, the instantaneous charging power restricts how
rapidly it can increase or decrease. Invariant observables can further
tighten these bounds by removing contributions to the energy variance that
leave the charging waveform unchanged. We have derived necessary and
sufficient saturation conditions and shown that the power and its ramp can
jointly saturate the scalar bound even when the instantaneous power is far
below its first-order bound. The minimum derivative order required for
scalar saturation can vary during a single charging process, revealing how
the evolution of the reduced battery state determines which energy
derivatives are needed to saturate the charging constraint.

\begin{acknowledgments}
We sincerely thank Marco G. Genoni, Francesco Albarelli and Eoin O'Connor
for their discussions on the relevant work. This work was supported by the
National Key R\&D Program of China (Grants No. 2021YFA1400900, No.
2021YFA0718300, and No. 2021YFA1400243), NSFC (Grants No. 12074105, No.
12104135, No. 12404377, and No. 61835013), National Natural Science
Foundation of China (Grant No. 62505079), China Postdoctoral Science
Foundation (Grant No. 2025M783380), Natural Science Foundation of Henan
Province (Grant No. 252300421995), Key Scientific Research Projects of Henan
Province Higher Education Institutions (Grant No. 26B140007), Henan
Provincial Key International Science and Technology Cooperation Project
(Grant No. 261111521200), Natural Science Basic Research Program of Shaanxi
Province (Grant No. 2026JC-YBQN-0053), and Shaanxi Association for Science
and Technology Young Talent Support Program (Grant No. 20260521). Wei Ye is
supported by the Jiangxi Provincial Natural Science Foundation (Grants No.
20232BAB211032 and No. 20252BAC240169) and the Scientific Research Startup
Foundation at Nanchang Hangkong University (Grant No. EA202204230).
\end{acknowledgments}

\clearpage
\onecolumngrid

{\large {\textbf{Supplemental Material}}}

We derive the matrix and scalar bounds on the charging waveform, establish
their equivalence and saturation conditions, and show how additional energy
derivatives and invariant observables tighten the bounds. We then evaluate
both bounds for the two battery models in the main text, including higher
derivatives and the endpoints of the charging interval.

\section{Existence of the operators $L^{(n)}$}

In quantum parameter estimation, the symmetric logarithmic derivative
provides an operator representation of the local variation of a quantum
state. In the present problem, the parameter is the evolution time $t$, and
we are interested not only in the first time derivative of the state, but
also in higher-order derivatives. These higher-order derivatives describe
the local shape of the charging trajectory and are therefore required to
characterize the charging waveform beyond the instantaneous power. At a
regular time $t$, assume that the reduced battery state $\rho $ is
differentiable up to order $N$. The spectral decomposition of the reduced
state is $\rho =\sum\limits_{a}p_{a}\left\vert a\right\rangle \left\langle
a\right\vert ,$ where the eigenvectors $\left\{ \left\vert a\right\rangle
\right\} $ form an orthonormal basis and the eigenvalues satisfy $p_{a}\geq 0
$ and $\sum\limits_{a}p_{a}=1.$ The eigenvalues determine which directions
in Hilbert space are occupied by the state. Eigenvectors with $p_{a}>0$
belong to the support of $\rho $, whereas eigenvectors with $p_{a}=0$ belong
to its kernel. This distinction is important because the Lyapunov equation
defining the symmetric-logarithmic-derivative-like operator may become
singular when the density matrix has zero eigenvalues. For each derivative
order $n$, we define symmetric-logarithmic-derivative-like operator $L^{(n)}$
through the Lyapunov equation%
\begin{equation}
\rho ^{\left( n\right) }=\frac{1}{2}\left\{ \rho ,L^{\left( n\right)
}\right\} .  \tag{S.1}
\end{equation}%
For $n=1$, Eq. (S.1) is exactly the defining equation of the usual symmetric
logarithmic derivative. Accordingly, $L^{\left( 1\right) }$ describes the
first-order tangent direction of the quantum-state trajectory. For $n\geq 2$%
, we use $L^{\left( n\right) }$ to denote the
symmetric-logarithmic-derivative-like operator associated with the $n$th
time derivative of the state. In this work, $L^{\left( 1\right) }$ is
related to the instantaneous charging power, $L^{\left( 2\right) }$ to the
power ramp, and higher-order operators to higher derivatives of the charging
waveform. The important point is that Eq. (S.1) is a linear operator
equation. Its solvability can therefore be analyzed by resolving it in the
eigenbasis of $\rho $. Then we expand the state derivative and the
symmetric-logarithmic-derivative-like operator in the eigenbasis of $\rho $,%
\begin{align}
\rho ^{\left( n\right) }& =\sum\limits_{a,b}\rho _{ab}^{(n)}\left\vert
a\right\rangle \left\langle b\right\vert ,  \notag \\
L^{\left( n\right) }& =\sum\limits_{a,b}L_{ab}^{(n)}\left\vert
a\right\rangle \left\langle b\right\vert ,  \tag{S.2}
\end{align}%
where $\rho _{ab}^{(n)}=\left\langle a\right\vert \rho ^{\left( n\right)
}\left\vert b\right\rangle $ and $L_{ab}^{(n)}=\left\langle a\right\vert
L^{\left( n\right) }\left\vert b\right\rangle $ are the corresponding matrix
elements respectively. Taking the matrix elements of Eq. (S.1) in the
eigenbasis of $\rho $ gives%
\begin{equation}
\rho _{ab}^{(n)}=\frac{p_{a}+p_{b}}{2}L_{ab}^{(n)}.  \tag{S.3}
\end{equation}%
Equation (S.3) is the central relation for determining the higher-order
symmetric-logarithmic-derivative-like operator. It shows that each matrix
element of $L^{\left( n\right) }$ is determined independently by the
corresponding matrix element of $\rho ^{\left( n\right) }$, with the
coefficient $p_{a}+p_{b}$ acting as the denominator of the problem. Whenever 
$p_{a}+p_{b}>0,$ the corresponding matrix element of $L^{\left( n\right) }$
is uniquely determined as%
\begin{equation}
L_{ab}^{(n)}=\frac{2\rho _{ab}^{(n)}}{p_{a}+p_{b}}.  \tag{S.4}
\end{equation}%
Since $\rho ^{\left( n\right) }$ is Hermitian, the solution obtained from
Eq. (S.4) satisfies $L_{ab}^{(n)}=\left( L_{ba}^{(n)}\right) ^{\ast }.$
Therefore, whenever the solution exists, it can be chosen Hermitian, as
required for an symmetric-logarithmic-derivative-like operator.

\subsection{Full-rank states}

Suppose first that $\rho $ is full rank. Then we have $p_{a}>0$ for every $a$
and $p_{a}+p_{b}>0$ for every pair $\left( a,b\right) $. Equation (S.4)
therefore determines every matrix element of $L^{\left( n\right) }$, and the
solution is%
\begin{equation}
L^{\left( n\right) }=\sum\limits_{a,b}\frac{2\rho _{ab}^{(n)}}{p_{a}+p_{b}}%
\left\vert a\right\rangle \left\langle b\right\vert .  \tag{S.5}
\end{equation}%
\ Hence, for a full-rank state, the higher-order
symmetric-logarithmic-derivative-like operator always exists and is unique.

\subsection{Rank-deficient states}

Now suppose that $\rho $ is rank deficient, some eigenvalues satisfy $%
p_{a}=0.$ For a pair of indices $a,b$ such that $p_{a}=p_{b}=0$, Eq. (S.3)
reduces to $\rho _{ab}^{(n)}=0.$ In this sector, the right-hand side of Eq.
(S.3) vanishes independently of the value of $L_{ab}^{(n)}$. Therefore, if $%
\rho _{ab}^{(n)}=0,$ then Eq. (S.3) is satisfied for any value of $%
L_{ab}^{(n)}$. The corresponding matrix element is not fixed by the Lyapunov
equation. It is therefore nonunique, and one may set it to zero by
convention. However, if $\rho _{ab}^{(n)}\neq 0,$ then Eq. (S.3) cannot be
satisfied for any finite value of $L_{ab}^{(n)}$. The right-hand side is
identically zero regardless of the choice of $L_{ab}^{(n)}$, whereas the
left-hand side is nonzero. In that case, the Lyapunov equation has no
solution. Therefore, the necessary and sufficient existence condition is $%
\rho _{ab}^{(n)}=0$ for all $(a,b)$ satisfying $p_{a}=p_{b}=0.$ This
condition has a simple geometric meaning. The $n$th state derivative is not
allowed to create a component entirely inside the kernel of the
instantaneous state. A change in the support of the density matrix cannot be
represented by the anticommutator with the original state. To express this
result without referring to a particular eigenbasis, define the support
projector%
\begin{equation}
\Pi _{\rho }=\sum\limits_{p_{a}>0}\left\vert a\right\rangle \left\langle
a\right\vert ,  \tag{S.6}
\end{equation}%
and the kernel projector%
\begin{equation}
\Pi _{0}=I-\Pi _{\rho }=\sum\limits_{p_{a}=0}\left\vert a\right\rangle
\left\langle a\right\vert .  \tag{S.7}
\end{equation}%
The operator $\Pi _{0}\rho ^{\left( n\right) }\Pi _{0}$ contains exactly
those matrix elements of $\rho ^{\left( n\right) }$ whose bra and ket
indices both belong to the kernel%
\begin{equation}
\Pi _{0}\rho ^{\left( n\right) }\Pi _{0}=\sum\limits_{p_{a}=p_{b}=0}\rho
_{ab}^{(n)}\left\vert a\right\rangle \left\langle b\right\vert .  \tag{S.8}
\end{equation}%
Hence, the necessary and sufficient existence condition for the existence of
the higher-order symmetric-logarithmic-derivative-like operator is
equivalent to%
\begin{equation}
\Pi _{0}\rho ^{\left( n\right) }\Pi _{0}=0.  \tag{S.9}
\end{equation}%
When Eq. (S.9) holds, all matrix elements with $p_{a}+p_{b}>0$ are fixed by
Eq. (S.4), while the matrix elements entirely inside the kernel remain
arbitrary. A convenient canonical solution is obtained by setting the
kernel-kernel block to zero%
\begin{equation}
L^{\left( n\right) }=\sum\limits_{p_{a}+p_{b}>0}\frac{2\rho _{ab}^{(n)}}{%
p_{a}+p_{b}}\left\vert a\right\rangle \left\langle b\right\vert .  \tag{S.10}
\end{equation}%
The arbitrary part of $L^{\left( n\right) }$ does not affect any expectation
value evaluated with $\rho $, since $\rho \Pi _{0}=0$ and $\Pi _{0}\rho =0.$

\subsection{Pure states}

A pure state $\rho \left( t\right) =\left\vert \psi \left( t\right)
\right\rangle \left\langle \psi \left( t\right) \right\vert $ is the most
singular case since its density matrix has rank one. The corresponding
support projector and kernel projector are given by%
\begin{equation}
P=\left\vert \psi \right\rangle \left\langle \psi \right\vert ,\text{ }%
Q=I-\left\vert \psi \right\rangle \left\langle \psi \right\vert .  \tag{S.11}
\end{equation}%
The projector $P$ selects the one-dimensional subspace occupied by the
state, while $Q$ projects onto the entire orthogonal complement. In
particular, $Q\left\vert \psi \right\rangle =0$ and $\left\langle \psi
\right\vert Q=0.$ The first derivative of the density matrix is%
\begin{equation}
\dot{\rho}=\left\vert \dot{\psi}\right\rangle \left\langle \psi \right\vert
+\left\vert \psi \right\rangle \left\langle \dot{\psi}\right\vert . 
\tag{S.12}
\end{equation}%
Projecting this derivative onto the kernel on both sides gives%
\begin{align}
Q\dot{\rho}Q& =Q\left\vert \dot{\psi}\right\rangle \left\langle \psi
\right\vert Q+Q\left\vert \psi \right\rangle \left\langle \dot{\psi}%
\right\vert Q  \notag \\
& =0  \tag{S.13}
\end{align}%
The existence condition Eq. (S.9) is thus always satisfied for the first
derivative of a differentiable pure state. Consequently, the first-order
symmetric-logarithmic-derivative-like operators exists for every
differentiable pure state. To understand the second derivative,
differentiate the density matrix once more%
\begin{equation}
\ddot{\rho}=\left\vert \ddot{\psi}\right\rangle \left\langle \psi
\right\vert +2\left\vert \dot{\psi}\right\rangle \left\langle \dot{\psi}%
\right\vert +\left\vert \psi \right\rangle \left\langle \ddot{\psi}%
\right\vert .  \tag{S.14}
\end{equation}%
The factor of $2$ appears since the derivative can act on either factor in
the product $\left\vert \psi \right\rangle \left\langle \psi \right\vert $.
Projecting onto the kernel gives%
\begin{align}
Q\ddot{\rho}Q& =Q\left\vert \ddot{\psi}\right\rangle \left\langle \psi
\right\vert Q+2Q\left\vert \dot{\psi}\right\rangle \left\langle \dot{\psi}%
\right\vert Q+Q\left\vert \psi \right\rangle \left\langle \ddot{\psi}%
\right\vert Q  \notag \\
& =2Q\left\vert \dot{\psi}\right\rangle \left\langle \dot{\psi}\right\vert Q.
\tag{S.15}
\end{align}%
Introducing the component of the state velocity orthogonal to the state
itself $\left\vert \dot{\psi}_{\perp }\right\rangle \equiv Q\left\vert \dot{%
\psi}\right\rangle $, we obtain%
\begin{equation}
Q\ddot{\rho}Q=2\left\vert \dot{\psi}_{\perp }\right\rangle \left\langle \dot{%
\psi}_{\perp }\right\vert .  \tag{S.16}
\end{equation}%
Equation (S.16) has a direct geometric interpretation. The kernel-kernel
block of the second state derivative is generated by the component of the
state velocity that points away from the instantaneous ray $\left\vert \psi
\right\rangle $. If the state moves into a genuinely new Hilbert-space
direction, then $\left\vert \dot{\psi}_{\perp }\right\rangle \neq 0$, and
the second derivative develops a nonzero component inside the kernel.
According to the general existence condition, the second-order
symmetric-logarithmic-derivative-like operator exists if and only if $Q\ddot{%
\rho}Q=0,$ which is equivalent to 
\begin{equation}
\left\vert \dot{\psi}_{\perp }\right\rangle =Q\left\vert \dot{\psi}%
\right\rangle =0.  \tag{S.17}
\end{equation}%
Therefore, a nonzero component of the state velocity orthogonal to the
current state prevents the existence of a finite second-order
symmetric-logarithmic-derivative-like operator. In contrast, the first-order
symmetric-logarithmic-derivative-like operator always exists for a
differentiable pure state. In general, for a pure state, the $n$th
derivative of the density matrix is%
\begin{equation}
\rho ^{\left( n\right) }=\frac{d^{n}}{dt^{n}}\left( \left\vert \psi
\right\rangle \left\langle \psi \right\vert \right)
=\sum\limits_{k=0}^{n}\left( 
\begin{array}{c}
n \\ 
k%
\end{array}%
\right) \left\vert \psi ^{\left( k\right) }\right\rangle \left\langle \psi
^{\left( n-k\right) }\right\vert ,  \tag{S.18}
\end{equation}%
where $\left\vert \psi ^{\left( k\right) }\right\rangle \equiv \left.
d^{k}\left\vert \psi \right\rangle \right/ dt^{k}$ and $\left\vert \psi
^{\left( 0\right) }\right\rangle \equiv \left\vert \psi \right\rangle .$
Since $Q\left\vert \psi \right\rangle =0$ and $\left\langle \psi \right\vert
Q=0,$ the terms with $k=0$ and $k=n$ vanish after projection onto the
kernel. Therefore, the kernel-kernel block is given by%
\begin{equation}
Q\rho ^{\left( n\right) }Q=\sum\limits_{k=1}^{n-1}\left( 
\begin{array}{c}
n \\ 
k%
\end{array}%
\right) Q\left\vert \psi ^{\left( k\right) }\right\rangle \left\langle \psi
^{\left( n-k\right) }\right\vert Q.  \tag{S.19}
\end{equation}%
Combining Eq. (S.19) with the general existence condition in Eq. (S.9), we
find that the $n$th-order symmetric-logarithmic-derivative-like operator
exists if and only if%
\begin{equation}
\sum\limits_{k=1}^{n-1}\left( 
\begin{array}{c}
n \\ 
k%
\end{array}%
\right) Q\left\vert \psi ^{\left( k\right) }\right\rangle \left\langle \psi
^{\left( n-k\right) }\right\vert Q=0.  \tag{S.20}
\end{equation}%
For $n=1$, the sum in Eq. (S.20) is empty, and the first-order
symmetric-logarithmic-derivative-like operator always exists. For $n=2$, Eq.
(S.20) reduces to $2Q\left\vert \dot{\psi}\right\rangle \left\langle \dot{%
\psi}\right\vert Q=0,$ which is equivalent to $Q\left\vert \dot{\psi}%
\right\rangle =0.$ Equation (S.20) is the general pure-state existence
criterion for higher-order symmetric-logarithmic-derivative-like operators.
It shows that the existence of an $n$th-order operator is determined by the
components of the lower-order state derivatives in the subspace orthogonal
to the instantaneous state. For full-rank mixed states, this singularity is
absent since $p_{a}+p_{b}>0$ for every pair of eigenstates.

\section{State-dependent operator geometry}

For Hermitian operators $A$ and $B,$ we introduce the state-dependent
operator inner product 
\begin{equation}
\left\langle A,B\right\rangle _{\rho }\equiv \frac{1}{2}\text{Tr}\left[ \rho
\left\{ A,B\right\} \right] ,  \tag{S.22}
\end{equation}%
which provides a common geometry for comparing physical observables with the
operators representing the local state dynamics. Evaluating it on the same
operator defines the associated squared seminorm, 
\begin{equation}
\left\Vert A\right\Vert _{\rho }^{2}\equiv \left\langle A,A\right\rangle
_{\rho }=\text{Tr}\left( \rho A^{2}\right) \geq 0.  \tag{S.23}
\end{equation}%
The quantity $\left\Vert A\right\Vert _{\rho }^{2}$ is the second moment of $%
A$ in the state $\rho $; for a centered observable, it equals its variance.
Thus, the geometry weights operator magnitudes according to the
instantaneous battery state. The connection to the charging waveform follows
from the Eq. (S.1). For a time-independent battery Hamiltonian $H_{B}$,
cyclicity of the trace gives%
\begin{align}
J_{n}& =\text{Tr}\left[ \rho ^{\left( n\right) }H_{B}\right]   \notag \\
& =\frac{1}{2}\text{Tr}\left[ \left\{ \rho ,L^{\left( n\right) }\right\}
H_{B}\right]   \notag \\
& =\frac{1}{2}\text{Tr}\left[ \rho \left\{ H_{B},L^{\left( n\right)
}\right\} \right]   \notag \\
& =\left\langle H_{B},L^{\left( n\right) }\right\rangle _{\rho }.  \tag{S.24}
\end{align}%
Equation (S.24) expresses each energy derivative as the overlap between the
battery Hamiltonian and the corresponding dynamical operator. The battery
Hamiltonian $H_{B}$ specifies how changes in the state contribute to stored
energy, whereas $L^{\left( n\right) }$ represents the $n$th state derivative
in the state-dependent geometry. Their overlap determines the instantaneous
power for $n=1$, the power ramp for $n=2$, and the higher waveform
derivatives for $n>2$. A dynamical direction orthogonal to $H_{B}$ therefore
makes no contribution to the corresponding energy derivative. The mutual
overlaps of these dynamical operators define the information matrix%
\begin{equation}
\mathcal{I}_{mn}^{\left( N\right) }=\left\langle L^{\left( m\right)
},L^{\left( n\right) }\right\rangle _{\rho },  \tag{S.25}
\end{equation}%
where diagonal elements $\mathcal{I}_{nn}^{\left( N\right) }=\left\Vert
L^{\left( n\right) }\right\Vert _{\rho }^{2}$ quantify the squared
magnitudes of the individual dynamical directions, while its off-diagonal
elements describe their geometric overlaps. These overlaps identify
correlations between derivative orders in the underlying state dynamics and
thereby determine how the waveform components are jointly constrained. In
particular, $\mathcal{I}_{11}^{\left( N\right) }$ is the quantum Fisher
information associated with time. To prove the positive semidefinite of the
information matrix, consider an arbitrary real vector $u=(u_{1},...,u_{N})%
\in R^{N}$ and construct the Hermitian operator $L_{u}=\sum%
\limits_{n=1}^{N}u_{n}L^{(n)},$ we find%
\begin{align}
u^{\text{T}}\mathcal{I}^{\left( N\right) }u& =\sum\limits_{m,n}u_{m}u_{n}%
\mathcal{I}_{mn}^{\left( N\right) }  \notag \\
& =\sum\limits_{m,n}u_{m}u_{n}\left\langle L^{(m)},L^{(n)}\right\rangle
_{\rho }  \notag \\
& =\left\langle
\sum\limits_{m}u_{m}L^{(m)},\sum\limits_{n}u_{n}L^{(n)}\right\rangle _{\rho }
\notag \\
& =\left\langle L_{u},L_{u}\right\rangle _{\rho }  \notag \\
& =\left\Vert L_{u}\right\Vert _{\rho }^{2}\geq 0.  \tag{S.26}
\end{align}%
Hence, $\mathcal{I}^{\left( N\right) }$ is a real, symmetric, positive
semidefinite matrix. Equation (S.26) also identifies the meaning of its
quadratic form: it measures the squared magnitude of any chosen linear
combination of the dynamical directions. Not all fluctuations of $H_{B}$
contribute to the charging waveform. Following the approach of Ref. [16], we
remove components that are orthogonal to every dynamical operator considered
here. Specifically, we introduce a set of invariant observables $\left\{
\Phi \right\} _{\mu =1}^{M}$ satisfying $\left\langle \Phi _{\mu },L^{\left(
n\right) }\right\rangle _{\rho }=0$, which means that $\Phi _{\mu }$ does
not contribute to any component of the waveform vector $\mathbf{J}%
_{B}^{\left( N\right) }\left( t\right) $. Furthermore, we assume that the
invariant observables are orthonormal $\left\langle \Phi _{\mu },\Phi
_{v}\right\rangle =\delta _{\mu v}$ and define 
\begin{equation}
H_{B}^{\perp }=H_{B}-\sum\limits_{\mu =1}^{M}\left\langle H_{B},\Phi _{\mu
}\right\rangle _{\rho }\Phi _{\mu }.  \tag{S.27}
\end{equation}%
This subtraction removes the projection of $H_{B}$ onto the selected
invariant subspace. All projections and overlaps are evaluated at the same
time. Orthonormality ensures that the remaining operator is orthogonal to
each selected invariant observable

\begin{align}
& \left\langle H_{B}^{\perp },\Phi _{v}\right\rangle _{\rho }  \notag \\
& =\left\langle H_{B},\Phi _{v}\right\rangle _{\rho }-\sum\limits_{\mu
=1}^{M}\left\langle H_{B},\Phi _{\mu }\right\rangle _{\rho }\left\langle
\Phi _{\mu },\Phi _{v}\right\rangle _{\rho }  \notag \\
& =\left\langle H_{B},\Phi _{v}\right\rangle _{\rho }-\sum\limits_{\mu
=1}^{M}\left\langle H_{B},\Phi _{\mu }\right\rangle _{\rho }\delta _{\mu v} 
\notag \\
& =0.  \tag{S.28}
\end{align}%
At the same time, the subtraction preserves every waveform component since
the removed observables are orthogonal to all $L^{(n)}$%
\begin{align}
& \left\langle H_{B}^{\perp },L^{(n)}\right\rangle _{\rho }  \notag \\
& =\left\langle H_{B},L^{(n)}\right\rangle _{\rho }-\sum\limits_{\mu
=1}^{M}\left\langle H_{B},\Phi _{\mu }\right\rangle _{\rho }\left\langle
\Phi _{\mu },L^{(n)}\right\rangle _{\rho }  \notag \\
& =\left\langle H_{B},L^{(n)}\right\rangle _{\rho }  \notag \\
& =J_{n}.  \tag{S.29}
\end{align}%
Equations (S.28) and (S.29) separate the invariant contribution from the
part of the Hamiltonian needed to represent the energy derivatives. This is
a geometric decomposition used to sharpen the bound; it does not alter the
physical Hamiltonian or the charging dynamics. The corresponding effective
battery-energy fluctuation is defined as%
\begin{align}
D_{B}^{\text{eff}}& \equiv \left\langle H_{B}^{\perp },H_{B}^{\perp
}\right\rangle _{\rho }  \notag \\
& =\left\langle H_{B},H_{B}\right\rangle _{\rho }-\sum\limits_{\mu
=1}^{M}\left\langle H_{B},\Phi _{\mu }\right\rangle _{\rho }^{2},  \tag{S.30}
\end{align}%
which measures the squared magnitude remaining after the selected invariant
components have been removed. If the identity operator is the only invariant
observable, $\Phi _{\mu }=I,$ then $H_{B}^{\perp }=H_{B}-\left\langle
H_{B}\right\rangle _{\rho }I,$ and hence $D_{B}^{\text{eff}}=\Delta
H_{B}^{2}.$ If additional conserved quantities or invariant observables are
present, $D_{B}^{\text{eff}}$ is smaller than the ordinary energy variance
and therefore yields a tighter bound. In particular, when $\Phi _{1}=I$,%
\begin{align}
D_{B}^{\text{eff}}& =\left\langle H_{B},H_{B}\right\rangle _{\rho
}-\sum\limits_{\mu =1}^{M}\left\langle H_{B},\Phi _{\mu }\right\rangle
_{\rho }^{2}  \notag \\
& =\Delta H_{B}^{2}-\sum\limits_{\mu =2}^{M}\left\langle H_{B},\Phi _{\mu
}\right\rangle _{\rho }^{2}  \notag \\
& \leq \Delta H_{B}^{2}.  \tag{S.31}
\end{align}%
Thus, additional invariants cannot weaken the fluctuation bound. The
reduction is strict whenever at least one additional invariant has a nonzero
overlap with $H_{B}$. Physically, the improvement arises from excluding
energy fluctuations that are present in the battery state but do not
contribute to any of the waveform derivatives under consideration. The
projection in Eq. (S.27) is optimal among all subtractions from the same
invariant subspace. To prove this, we consider that an arbitrary subtraction
within their span takes the form

\begin{equation}
H_{B}^{f}=H_{B}-\sum\limits_{\mu =1}^{M}f_{\mu }\Phi _{\mu },  \tag{S.32}
\end{equation}%
where $f_{\mu }\in R.$ Here, the coefficients $f_{\mu }$ specify how much of
each invariant observable is removed. This construction changes the operator
used to evaluate the bound; it does not modify the physical battery
Hamiltonian or the charging dynamics. The orthogonality of the invariant
observables to every $L^{(n)}$ ensures that the subtraction preserves the
waveform components, i.e.,

\begin{align}
& \left\langle H_{B}^{f},L^{(n)}\right\rangle _{\rho }  \notag \\
& =\left\langle H_{B}-\sum\limits_{\mu =1}^{M}f_{\mu }\Phi _{\mu
},L^{(n)}\right\rangle _{\rho }  \notag \\
& =\left\langle H_{B},L^{(n)}\right\rangle _{\rho }  \notag \\
& =J_{n}.  \tag{S.33}
\end{align}%
Thus, every choice of $f_{\mu }$ gives the same instantaneous power, power
ramp, and higher derivatives considered here. Nevertheless, the
corresponding fluctuation $D_{B}^{f}\equiv \left\langle
H_{B}^{f},H_{B}^{f}\right\rangle _{\rho }$ depends on the subtraction
coefficients. Since this quantity enters the right-hand side of the waveform
bounds, minimizing it gives the strongest bound obtainable by subtracting
observables from the specified invariant subspace. Then we prove that the
optimal subtraction $f_{\mu }^{\text{opt}}=\left\langle H_{B},\Phi _{\mu
}\right\rangle _{\rho }$ minimizes $D_{B}^{f}.$ For this reason, we compare
an arbitrary subtraction with the optimal subtraction. Their difference lies
entirely in the invariant subspace

\begin{align}
& H_{B}^{f}-H_{B}^{\perp }  \notag \\
& =H_{B}-\sum\limits_{\mu =1}^{M}f_{\mu }\Phi _{\mu }-\left(
H_{B}-\sum\limits_{\mu =1}^{M}\left\langle H_{B},\Phi _{\mu }\right\rangle
_{\rho }\Phi _{\mu }\right)  \notag \\
& =\sum\limits_{\mu =1}^{M}\left( \left\langle H_{B},\Phi _{\mu
}\right\rangle _{\rho }-f_{\mu }\right) \Phi _{\mu }  \notag \\
& =\sum\limits_{\mu =1}^{M}c_{\mu }\Phi _{\mu }.  \tag{S.34}
\end{align}%
The coefficients $c_{\mu }$ therefore quantify the invariant components left
over by an arbitrary subtraction. Since these components are orthogonal to $%
H_{B}^{\perp }$, they cannot cancel any part of its squared norm. Instead,
they contribute an additional nonnegative term

\begin{align}
\left\langle H_{B}^{f},H_{B}^{f}\right\rangle _{\rho }& =\left\langle
H_{B}^{\perp }+\sum\limits_{\mu =1}^{M}c_{\mu }\Phi _{\mu },H_{B}^{\perp
}+\sum\limits_{v=1}^{M}c_{v}\Phi _{v}\right\rangle _{\rho }  \notag \\
& =\left\langle H_{B}^{\perp },H_{B}^{\perp }\right\rangle _{\rho
}+2\sum\limits_{\mu =1}^{M}c_{\mu }\left\langle H_{B}^{\perp },\Phi _{\mu
}\right\rangle _{\rho }+\sum\limits_{\mu ,v=1}^{M}c_{\mu }c_{v}\left\langle
\Phi _{\mu },\Phi _{v}\right\rangle _{\rho }  \notag \\
& =D_{B}^{\text{eff}}+\sum\limits_{\mu =1}^{M}c_{\mu }^{2}.  \tag{S.35}
\end{align}%
In the last step, the cross term vanishes by orthogonality, while the final
double sum reduces to a sum of squares by orthonormality. This is the
Pythagorean decomposition associated with the state-dependent operator
geometry. Substituting the coefficients $c_{\mu }$ gives

\begin{align}
D_{B}^{f}& =D_{B}^{\text{eff}}+\sum\limits_{\mu =1}^{M}\left( \left\langle
H_{B},\Phi _{\mu }\right\rangle -f_{\mu }\right) ^{2}  \notag \\
& \geq D_{B}^{\text{eff}}.  \tag{S.36}
\end{align}%
This identity establishes both the minimum and its equality condition. Every
deviation from the projection coefficients increases the fluctuation by the
squared distance between the chosen coefficients and their optimal values.
Equality holds if and only if%
\begin{equation}
f_{\mu }=f_{\mu }^{\text{opt}}=\left\langle H_{B},\Phi _{\mu }\right\rangle
_{\rho }.  \tag{S.37}
\end{equation}%
The optimal subtraction therefore removes fluctuations associated with the
selected invariant observables without changing any of the charging-waveform
components. The resulting $D_{B}^{\text{eff}}$ is the smallest fluctuation
entering the bound within this class of subtractions. This optimality is
relative to the chosen invariant subspace: identifying additional invariant
observables can reduce the remaining fluctuation further.

\section{Proofs of the charging-waveform bounds and their saturation
conditions}

\subsection{Proofs of the two waveform bounds}

For any real vector $u=(u_{1},...,u_{N})^{\text{T}}$, let $%
L_{u}=\sum_{n=1}^{N}u_{n}L^{(n)}$ denote the corresponding linear
combination of dynamical operators. The same linear combination of energy
derivatives, $u^{\text{T}}\mathbf{J}_{B}^{\left( N\right) }$, is given by
the state-dependent inner product of $H_{B}^{\perp }$ with $L_{u}$: 
\begin{equation}
u^{\text{T}}\mathbf{J}_{B}^{\left( N\right)
}=\sum_{n=1}^{N}u_{n}\left\langle H_{B}^{\perp },L^{(n)}\right\rangle _{\rho
}=\left\langle H_{B}^{\perp },L_{u}\right\rangle _{\rho }.  \tag{S.38}
\end{equation}%
Thus, each linear combination of the energy derivatives is the overlap of $%
H_{B}^{\perp }$ with the corresponding combination of dynamical operators.
Applying the Cauchy--Schwarz inequality to the Eq. (S.38), we obtain
Applying the Cauchy--Schwarz inequality to the two operators $H_{B}^{\perp }$
and $L_{u}$, and using $\left\Vert L_{u}\right\Vert _{\rho }^{2}=u^{\text{T}}%
\mathcal{I}^{\left( N\right) }u$, gives 
\begin{align}
\left( u^{\text{T}}\mathbf{J}_{B}^{\left( N\right) }\right) ^{2}&
=\left\vert \left\langle H_{B}^{\perp },L_{u}\right\rangle _{\rho
}\right\vert ^{2}  \notag \\
& \leq \left\Vert H_{B}^{\perp }\right\Vert _{\rho }^{2}\left\Vert
L_{u}\right\Vert _{\rho }^{2}  \notag \\
& =D_{B}^{\text{eff}}u^{\text{T}}\mathcal{I}^{\left( N\right) }u  \tag{S.39}
\end{align}%
Since Eq. (S.39) holds for every real $u$, it is equivalent to the matrix
waveform bound 
\begin{equation}
\mathbf{J}_{B}^{\left( N\right) }\left( \mathbf{J}_{B}^{\left( N\right)
}\right) ^{\text{T}}\preceq D_{B}^{\text{eff}}\mathcal{I}^{(N)}.  \tag{S.40}
\end{equation}%
Indeed, the difference between the right- and left-hand sides is a real
symmetric matrix whose quadratic form is nonnegative in every direction.
Equation (S.40) therefore constrains the waveform derivatives jointly,
including the relations between different derivative orders encoded in the
off-diagonal entries of $\mathcal{I}^{(N)}$.

To derive the scalar bound, we first account for the possibility that $%
\mathcal{I}^{(N)}$ is singular. If $v\in \ker \mathcal{I}^{(N)}$, then $%
\left\Vert L_{v}\right\Vert _{\rho }^{2}=v^{\text{T}}\mathcal{I}^{\left(
N\right) }v=0$, and Eq. (S.39) gives $v^{\text{T}}\mathbf{J}_{B}^{\left(
N\right) }=0$. Thus, any linear dependence among the dynamical operators in
the state-dependent geometry imposes the same linear relation on the energy
derivatives. Since $\mathcal{I}^{(N)}$ is real and symmetric, this
establishes the range condition%
\begin{equation}
\mathbf{J}_{B}^{\left( N\right) }\in \left( \ker \mathcal{I}^{(N)}\right)
^{\perp }=\text{Ran}\mathcal{I}^{(N)}.  \tag{S.41}
\end{equation}%
Let $\alpha =\left( \mathcal{I}^{(N)}\right) ^{+}\mathbf{J}_{B}^{\left(
N\right) }$, where the superscript $+$ denotes the Moore--Penrose
pseudoinverse. Since $\mathcal{I}^{(N)}\left( \mathcal{I}^{(N)}\right) ^{+}$
projects onto Ran$\mathcal{I}^{(N)}$, Eq. (S.41) gives%
\begin{equation}
\mathcal{I}^{(N)}\alpha =\mathcal{I}^{(N)}\left( \mathcal{I}^{(N)}\right)
^{+}\mathbf{J}_{B}^{\left( N\right) }=\mathbf{J}_{B}^{\left( N\right) }. 
\tag{S.42}
\end{equation}%
\ With these coefficients, the residual 
\begin{equation}
R_{N}=H_{B}^{\perp }-\sum\limits_{n=1}^{N}\alpha _{n}L^{\left( n\right) }, 
\tag{S.43}
\end{equation}%
is orthogonal to every derivative operator%
\begin{align}
\left\langle L^{\left( m\right) },R_{N}\right\rangle _{\rho }& =\left\langle
L^{\left( m\right) },H_{B}^{\perp }\right\rangle _{\rho
}-\sum\limits_{n=1}^{N}\alpha _{n}\left\langle L^{\left( m\right)
},L^{\left( n\right) }\right\rangle _{\rho }  \notag \\
& =\left( \mathbf{J}_{B}^{\left( N\right) }\right) _{m}-\left( \mathcal{I}%
^{(N)}\alpha \right) _{m}  \notag \\
& =0.  \tag{S.44}
\end{align}%
Accordingly, $\sum_{n=1}^{N}\alpha _{n}L^{\left( n\right) }$ is the
orthogonal projection of $H_{B}^{\perp }$ onto the span of the derivative
operators, with operators that differ by zero state-dependent norm
identified. The residual $R_{N}$ is the part of the energy observable that
none of the first $N$ derivatives detects. Expanding the squared norm of
this residual and using Eq. (S.42), we obtain%
\begin{align}
\left\Vert R_{N}\right\Vert _{\rho }^{2}& =\left\langle H_{B}^{\perp
}-\sum\limits_{m=1}^{N}\alpha _{m}L^{\left( m\right) },H_{B}^{\perp
}-\sum\limits_{n=1}^{N}\alpha _{n}L^{\left( n\right) }\right\rangle _{\rho }
\notag \\
& =D_{B}^{\text{eff}}-2\sum\limits_{n=1}^{N}\alpha _{n}\left\langle
H_{B}^{\perp },L^{\left( n\right) }\right\rangle _{\rho
}+\sum\limits_{m,n=1}^{N}\alpha _{m}\alpha _{n}\left\langle L^{\left(
m\right) },L^{\left( n\right) }\right\rangle _{\rho }  \notag \\
& =D_{B}^{\text{eff}}-2\alpha ^{\text{T}}\mathbf{J}_{B}^{\left( N\right)
}+\alpha ^{\text{T}}\mathcal{I}^{(N)}\alpha   \notag \\
& =D_{B}^{\text{eff}}-\left( \mathbf{J}_{B}^{\left( N\right) }\right)
^{T}\left( \mathcal{I}^{(N)}\right) ^{+}\mathbf{J}_{B}^{\left( N\right) }, 
\tag{S.45}
\end{align}%
where the last equality also uses the symmetry of the pseudoinverse, while
the nonnegativity of $\left\Vert R_{N}\right\Vert _{\rho }^{2}$ proves the
scalar waveform bound%
\begin{equation}
W_{N}\equiv \left( \mathbf{J}_{B}^{\left( N\right) }\right) ^{\text{T}%
}\left( \mathcal{I}^{(N)}\right) ^{+}\mathbf{J}_{B}^{\left( N\right) }\leq
D_{B}^{\text{eff}}.  \tag{S.46}
\end{equation}%
Equation (S.45) also identifies the gap in this bound: $W_{N}$ is the
squared norm of the projected energy observable, and $D_{B}^{\text{eff}%
}-W_{N}$ is the squared norm of the part left unresolved. When $\mathcal{I}%
^{(N)}$ is invertible, the pseudoinverse reduces to the ordinary inverse.
When it is singular, a proposed waveform must satisfy both Eqs. (S.41) and
(S.46), because the pseudoinverse does not detect a component in $\ker 
\mathcal{I}^{(N)}$. For a waveform calculated from the state, Eq. (S.41)
holds automatically.

\subsection{Saturation conditions}

For a fixed real vector $u$, the matrix bound is saturated along $u$ when
the selected combination of waveform derivatives, $u^{\text{T}}\mathbf{J}%
_{B}^{\left( N\right) }=\sum_{n=1}^{N}u_{n}J_{n}$, satisfies $\left( u^{%
\text{T}}\mathbf{J}_{B}^{\left( N\right) }\right) ^{2}=D_{B}^{\text{eff}}u^{%
\text{T}}\mathcal{I}^{\left( N\right) }u$. Equality along one direction need
not imply equality of the two matrices in Eq. (S.40), which requires this
relation to hold for every $u$. To characterize directional saturation,
assume $D_{B}^{\text{eff}}>0$ and subtract from $L_{u}$ its projection onto $%
H_{B}^{\perp }$. Using Eq. (S.38) to expand the resulting squared norm gives
the exact difference between the two sides of Eq. (S.39)

\begin{align}
& D_{B}^{\text{eff}}u^{\text{T}}\mathcal{I}^{\left( N\right) }u-\left( u^{%
\text{T}}\mathbf{J}_{B}^{\left( N\right) }\right) ^{2}  \notag \\
& =D_{B}^{\text{eff}}\left\Vert L_{u}-\frac{u^{\text{T}}\mathbf{J}%
_{B}^{\left( N\right) }}{D_{B}^{\text{eff}}}H_{B}^{\perp }\right\Vert _{\rho
}^{2}.  \tag{S.47}
\end{align}%
The operator inside the norm is the part of $L_{u}$ that contributes to $%
\left\Vert L_{u}\right\Vert _{\rho }^{2}$ but not to the energy-derivative
combination $\left\langle H_{B}^{\perp },L_{u}\right\rangle _{\rho }$.
Equality holds precisely when this part has zero state-dependent norm. To
translate the vanishing of this norm into an operator condition, note that
any Hermitian $A$ satisfies%
\begin{align}
\left\Vert A\right\Vert _{\rho }^{2}& =\text{Tr}\left( \rho A^{2}\right) 
\notag \\
& =\sum\limits_{p_{a}>0}p_{a}\left\langle a\right\vert A^{2}\left\vert
a\right\rangle  \notag \\
& =\sum\limits_{p_{a}>0}p_{a}\left\Vert A\left\vert a\right\rangle
\right\Vert _{\rho }^{2},  \tag{S.48}
\end{align}%
where the last norm is the ordinary Hilbert-space norm. Each term is
nonnegative, so the sum vanishes if and only if $A\left\vert a\right\rangle
=0$ for every occupied eigenstate. With $\Pi _{\rho }$ denoting the support
projector, this is equivalent to

\begin{equation}
\left\Vert A\right\Vert _{\rho }^{2}=0\iff A\Pi _{\rho }=0.  \tag{S.49}
\end{equation}%
Combining Eqs. (S.47) and (S.49), we find that equality along $u$ holds if
and only if%
\begin{equation}
\left[ L_{u}-\frac{u^{\text{T}}\mathbf{J}_{B}^{\left( N\right) }}{D_{B}^{%
\text{eff}}}H_{B}^{\perp }\right] \Pi _{\rho }=0.  \tag{S.50}
\end{equation}%
For $u^{\text{T}}\mathcal{I}^{\left( N\right) }u>0$, this condition requires
a nonzero dynamical combination to align with the invariant-reduced energy
observable in the state-dependent geometry. By contrast, if $u\in \ker 
\mathcal{I}^{\left( N\right) }$, both sides of Eq. (S.39) vanish
automatically, so equality merely reflects a redundant combination of
derivative operators and does not establish scalar saturation.

To determine whether the two matrices in Eq. (S.40) are equal, it suffices
to examine their diagonal entries. Indeed, their difference is positive
semidefinite; if all its diagonal entries vanish, its trace is zero, and its
nonnegative eigenvalues must all be zero. Thus, complete matrix equality
holds if and only if $D_{B}^{\text{eff}}\mathcal{I}_{nn}^{\left( N\right)
}-J_{n}^{2}=0$ for every $n$. Complete matrix equality requires directional
equality for every $u$, which can be analyzed by introducing the residual
operators%
\begin{equation}
V_{n}=L^{\left( n\right) }-\frac{J_{n}}{D_{B}^{\text{eff}}}H_{B}^{\perp }. 
\tag{S.51}
\end{equation}%
Obviously, $V_{n}$ is the component of $L^{\left( n\right) }$ orthogonal to
the energy direction $\left\langle V_{n},H_{B}^{\perp }\right\rangle _{\rho
}=0.$ Then, we expand the inner product between two residual operators%
\begin{equation}
\left\langle V_{m},V_{n}\right\rangle _{\rho }=\mathcal{I}_{mn}^{\left(
N\right) }-\frac{J_{m}J_{n}}{D_{B}^{\text{eff}}}.  \tag{S.52}
\end{equation}%
Accordingly, every entry of the matrix gap is an overlap between the
corresponding residuals:%
\begin{equation}
\left[ D_{B}^{\text{eff}}\mathcal{I}^{\left( N\right) }-\mathbf{J}%
_{B}^{\left( N\right) }\left( \mathbf{J}_{B}^{\left( N\right) }\right) ^{%
\text{T}}\right] _{mn}=D_{B}^{\text{eff}}\left\langle
V_{m},V_{n}\right\rangle _{\rho }.  \tag{S.53}
\end{equation}%
If the matrices are equal, the diagonal entries of Eq. (S.53) give $\Vert
V_{n}\Vert _{\rho }^{2}=0$ for every $n$. Conversely, if every $V_{n}$ has
zero state-dependent norm, Cauchy--Schwarz inequality gives 
\begin{equation}
|\langle V_{m},V_{n}\rangle _{\rho }|^{2}\leq \Vert V_{m}\Vert _{\rho
}^{2}\Vert V_{n}\Vert _{\rho }^{2}=0,  \tag{S.54}
\end{equation}%
so the off-diagonal entries vanish as well. Combining this result with Eq.
(S.49), we obtain 
\begin{align}
& \mathbf{J}_{B}^{\left( N\right) }\left( \mathbf{J}_{B}^{\left( N\right)
}\right) ^{\text{T}}=D_{B}^{\text{eff}}\mathcal{I}^{\left( N\right) }  \notag
\\
& \quad \Longleftrightarrow \left[ L^{(n)}-\frac{J_{n}}{D_{B}^{\text{eff}}}%
H_{B}^{\perp }\right] \Pi _{\rho }=0.  \tag{S.55}
\end{align}%
Unlike equality for one specified $u$, complete matrix equality requires
each derivative operator to be proportional to $H_{B}^{\perp }$ on the
support. In particular, since $\mathbf{J}_{B}^{\left( N\right) }\left( 
\mathbf{J}_{B}^{\left( N\right) }\right) ^{\text{T}}$ has rank at most one,
complete matrix equality with $D_{B}^{\text{eff}}>0$ requires rank$\mathcal{I%
}^{\left( N\right) }\leq 1$. Rank one is not sufficient by itself: the
single independent dynamical direction must also be aligned with $%
H_{B}^{\perp }$.

For the scalar bound, Eq. (S.45) gives its equality condition directly.
Since $D_{B}^{\text{eff}}-W_{N}=\Vert R_{N}\Vert _{\rho }^{2}$, the bound is
saturated if and only if $R_{N}\Pi _{\rho }=0$. Substituting Eq. (S.43), we
obtain 
\begin{equation}
\left[ H_{B}^{\perp }-\sum_{n=1}^{N}\left[ \left( \mathcal{I}^{\left(
N\right) }\right) ^{+}\mathbf{J}_{B}^{\left( N\right) }\right] _{n}L^{(n)}%
\right] \Pi _{\rho }=0.  \tag{S.56}
\end{equation}%
This proves Eq. (7) of the main text. For a full-rank state, $\Pi _{\rho }$
is the identity. If $\mathcal{I}^{\left( N\right) }$ is also invertible, Eq.
(S.56) reduces to%
\begin{equation}
H_{B}^{\perp }=\sum\limits_{m,n=1}^{N}L^{(m)}\left( \left( \mathcal{I}%
^{(N)}\right) ^{-1}\right) _{mn}\left( \mathbf{J}_{B}^{\left( N\right)
}\right) _{n},  \tag{S.57}
\end{equation}%
which is Eq. (6) of the main text. The distinction between Eqs. (S.55) and
(S.56) is particularly clear at second order. Complete matrix equality
requires $L^{(1)}$ and $L^{(2)}$ each to be proportional to $H_{B}^{\perp }$
on the support. Scalar equality requires only that a linear combination of $%
L^{(1)}$ and $L^{(2)}$ reproduce $H_{B}^{\perp }$ there. Thus, the power and
its ramp can together saturate the second-order scalar bound even when their
dynamical directions are independent and complete matrix equality is
impossible.

\section{Monotonic tightening of the charging-waveform bounds}

\subsection{Adding waveform components}

For a fixed invariant set $\Phi $, consider the nested dynamical subspaces%
\begin{equation}
T_{N}=\text{span}\left\{ L^{(1)},...,L^{(N)}\right\} ,\text{ }T_{N}\subseteq
T_{N+1},  \tag{S.58}
\end{equation}%
where the span is taken over real coefficients, and orthogonality is defined
by the state-dependent operator inner product. Operators that differ by an
operator of zero state-dependent norm are identified. Let $P_{N}$ denote the
orthogonal projection onto $T_{N}$; this projection acts on observables and
should not be confused with a projector onto a subspace of the battery
Hilbert space. The projection of $H_{B}^{\perp }$ can be written as%
\begin{equation}
P_{N}H_{B}^{\perp }=\sum\limits_{n=1}^{N}c_{n}L^{(n)},  \tag{S.59}
\end{equation}%
where $c=\left( \mathcal{I}^{\left( N\right) }\right) ^{+}\mathbf{J}%
_{B}^{\left( N\right) }.$ To verify this expression, recall that $\mathbf{J}%
_{B}^{\left( N\right) }\in $Ran$\mathcal{I}^{(N)}$, so the chosen
coefficients satisfy $\mathcal{I}^{(N)}c=\mathbf{J}_{B}^{\left( N\right) }$.
The difference between $H_{B}^{\perp }$ and the proposed projection is
therefore orthogonal to every generator of $T_{N}$:%
\begin{align}
& \left\langle L^{(k)},H_{B}^{\perp
}-\sum\limits_{n=1}^{N}c_{n}L^{(n)}\right\rangle _{\rho }  \notag \\
& =J_{k}-\sum\limits_{n=1}^{N}\mathcal{I}_{kn}^{(N)}c_{n}  \notag \\
& =J_{k}-\left( \mathcal{I}^{(N)}c\right) _{k}  \notag \\
& =0.  \tag{S.60}
\end{align}%
These are the normal equations for the orthogonal projection. They remain
valid when the derivative operators are linearly dependent, since the
pseudoinverse selects a solution without requiring $\mathcal{I}^{\left(
N\right) }$ to be invertible. The squared norm of the projected observable is%
\begin{align}
\left\Vert P_{N}H_{B}^{\perp }\right\Vert _{\rho }^{2}& =\left\langle
\sum\limits_{m}c_{m}L^{(m)},\sum\limits_{n}c_{n}L^{(n)}\right\rangle   \notag
\\
& =\sum\limits_{m,n}c_{m}c_{n}\left\langle L^{(m)},L^{(n)}\right\rangle
_{\rho }  \notag \\
& =c^{\text{T}}\mathcal{I}^{\left( N\right) }c  \notag \\
& =\left( \mathbf{J}_{B}^{\left( N\right) }\right) ^{T}\left( \mathcal{I}%
^{\left( N\right) }\right) ^{+}\mathbf{J}_{B}^{\left( N\right) }  \notag \\
& =W_{N}\left[ H_{B};\Phi \right] .  \tag{S.61}
\end{align}%
Thus, $W_{N}$ measures the part of the invariant-reduced energy fluctuation
resolved by the first $N$ dynamical directions. Increasing the number of
derivatives enlarges the subspace onto which the same observable is
projected; it does not change the observable or its total effective
fluctuation. To establish monotonicity explicitly, compare the projections
onto $T_{N}$ and $T_{N+1}$. For every $k\leq N$, the projection property
gives%
\begin{align}
& \left\langle L^{(k)},P_{N+1}H_{B}^{\perp }-P_{N}H_{B}^{\perp
}\right\rangle _{\rho }  \notag \\
& =\left\langle L^{(k)},H_{B}^{\perp }\right\rangle _{\rho }-\left\langle
L^{(k)},H_{B}^{\perp }\right\rangle _{\rho }  \notag \\
& =0.  \tag{S.62}
\end{align}%
Consequently, the additional projected component is orthogonal to $T_{N}$,
and hence to $P_{N}H_{B}^{\perp }$. Expanding the squared norm of their sum
therefore yields%
\begin{align}
W_{N+1}\left[ H_{B};\Phi \right] & =\left\Vert P_{N+1}H_{B}^{\perp
}\right\Vert _{\rho }^{2}  \notag \\
& =\left\Vert P_{N}H_{B}^{\perp }\right\Vert _{\rho }^{2}+\left\Vert
P_{N+1}H_{B}^{\perp }-P_{N}H_{B}^{\perp }\right\Vert _{\rho }^{2}  \notag \\
& \geq W_{N}\left[ H_{B};\Phi \right] .  \tag{S.63}
\end{align}%
The orthogonality of the projection residual similarly gives%
\begin{align}
D_{B}^{\text{eff}}\left[ \Phi \right] & =\left\Vert P_{N}H_{B}^{\perp
}\right\Vert _{\rho }^{2}+\left\Vert H_{B}^{\perp }-P_{N}H_{B}^{\perp
}\right\Vert _{\rho }^{2}  \notag \\
& \geq W_{N}\left[ H_{B};\Phi \right] .  \tag{S.64}
\end{align}%
Combining Eqs. (S.63) and (S.64), we obtain%
\begin{align}
W_{1}\left[ H_{B};\Phi \right] & \leq W_{2}\left[ H_{B};\Phi \right] \leq
\cdots \leq W_{N}\left[ H_{B};\Phi \right]   \notag \\
& \leq W_{N^{\prime }}\left[ H_{B};\Phi \right] \leq D_{B}^{\text{eff}}\left[
\Phi \right] ,\text{ }N^{\prime }\geq N.  \tag{S.65}
\end{align}%
This proves Eq. (11) of the main text. The argument applies equally to any
two nested collections of derivative operators, even when the included
orders are not consecutive. In particular, the second-order case makes the
extra contribution particularly transparent, i.e.,%
\begin{equation}
W_{2}=W_{1}+\frac{R_{\text{res}}^{2}}{I_{2|1}}.  \tag{S.66}
\end{equation}%
Thus, second-order information produces a strict increase precisely when $R_{%
\text{res}}\neq 0$.

\subsection{Adding common invariant observables}

We now fix the derivative orders and enlarge the invariant set. Let $\Phi
=\left\{ \Phi _{1},...,\Phi _{M}\right\} $ be the original orthonormal
collection, and let $\Psi $ be an additional Hermitian observable satisfying 
\begin{equation}
\left\langle \Psi ,\Phi _{\mu }\right\rangle _{\rho }=0,\text{ }\left\Vert
\Psi \right\Vert _{\rho }^{2}=1,\text{ }\left\langle \Psi
,L^{(n)}\right\rangle _{\rho }=0.  \tag{S.67}
\end{equation}%
The first two conditions isolate a normalized invariant direction not
already contained in the original invariant subspace. The last condition
ensures that removing this direction leaves every waveform component under
consideration unchanged. If a newly identified invariant is not initially
orthogonal to the original set, its projection onto that set must first be
subtracted and the nonzero remainder normalized. Writing $\Phi ^{\prime
}=\Phi \cup \left\{ \Psi \right\} $, the two invariant-reduced energy
observables are related by%
\begin{align}
H_{B,\Phi }^{\perp }& =H_{B}-\sum\limits_{\mu =1}^{M}\left\langle H_{B},\Phi
_{\mu }\right\rangle _{\rho }\Phi _{\mu },  \notag \\
H_{B,\Phi ^{\prime }}^{\perp }& =H_{B,\Phi }^{\perp }-\left\langle
H_{B},\Psi \right\rangle _{\rho }\Psi .  \tag{S.68}
\end{align}%
This subtraction changes the observable used in the bound, not the physical
Hamiltonian or the state dynamics. Since $\Psi $ is orthogonal to the
original invariant set $\left\langle H_{B,\Phi }^{\perp },\Psi \right\rangle
=\left\langle H_{B},\Psi \right\rangle $, we have%
\begin{align}
D_{B}^{\text{eff}}\left[ \Phi ^{\prime }\right] & =\left\Vert H_{B,\Phi
^{\prime }}^{\perp }\right\Vert _{\rho }^{2}  \notag \\
& =\left\langle H_{B,\Phi }^{\perp },H_{B,\Phi }^{\perp }\right\rangle
_{\rho }-\left\langle H_{B},\Psi \right\rangle _{\rho }^{2}  \notag \\
& =D_{B}^{\text{eff}}\left[ \Phi \right] -\left\langle H_{B},\Psi
\right\rangle _{\rho }^{2}  \notag \\
& \leq D_{B}^{\text{eff}}\left[ \Phi \right] .  \tag{S.69}
\end{align}%
The reduction is exactly the squared projection of the energy observable
onto the new invariant direction. It is strictly positive only when $%
\left\langle H_{B},\Psi \right\rangle _{\rho }\neq 0$. Identifying an
additional invariant with no energy overlap does not improve the bound. At
the same time, the orthogonality of $\Psi $ to every $L^{(n)}$ gives%
\begin{align}
& \left\langle H_{B,\Phi ^{\prime }}^{\perp },L^{(n)}\right\rangle _{\rho } 
\notag \\
& =\left\langle H_{B,\Phi }^{\perp },L^{(n)}\right\rangle _{\rho
}-\left\langle H_{B},\Psi \right\rangle _{\rho }\left\langle \Psi
,L^{(n)}\right\rangle _{\rho }  \notag \\
& =J_{n}.  \tag{S.70}
\end{align}%
Hence $\mathbf{J}_{B}^{\left( N\right) }$ is unchanged. The information
matrix is unchanged as well, since it depends only on $\rho $ and the
symmetric-logarithmic-derivative-like operators, neither of which has been
modified. Consequently,%
\begin{align}
W_{N}\left[ H_{B};\Phi ^{\prime }\right] & =\left( \mathbf{J}_{B}^{\left(
N\right) }\right) ^{\text{T}}\left( \mathcal{I}^{(N)}\right) ^{+}\mathbf{J}%
_{B}^{\left( N\right) }  \notag \\
& =W_{N}\left[ H_{B};\Phi \right] .  \tag{S.71}
\end{align}%
Although the invariant set is retained in this notation, it does not alter $%
W_{N}$ for fixed state dynamics and derivative orders. Its role is to reduce
the effective fluctuation on the right-hand side. Applying the scalar
waveform bound to the enlarged invariant set and combining it with Eqs.
(S.69) and (S.71), we obtain%
\begin{align}
W_{N}\left[ H_{B};\Phi \right] & =W_{N}\left[ H_{B};\Phi ^{\prime }\right]  
\notag \\
& \leq D_{B}^{\text{eff}}\left[ \Phi ^{\prime }\right] \leq D_{B}^{\text{eff}%
}\left[ \Phi \right] .  \tag{S.72}
\end{align}%
This proves Eq. (12) of the main text. The argument extends directly to
several additional invariants. If $\Psi _{1},...,\Psi _{K}$ are mutually
orthonormal, orthogonal to the original invariant set, and orthogonal to all
the included symmetric-logarithmic-derivative-like operators, then%
\begin{equation}
D_{B}^{\text{eff}}\left[ \Phi ^{\prime }\right] =D_{B}^{\text{eff}}\left[
\Phi \right] -\sum\limits_{\alpha =1}^{K}\left\langle H_{B},\Psi _{\alpha
}\right\rangle _{\rho }^{2},  \tag{S.73}
\end{equation}%
where $\Phi ^{\prime }=\Phi \cup \left\{ \Psi _{1},...,\Psi _{K}\right\} .$
Only the newly added orthonormal directions enter the sum. The waveform
vector and information matrix remain unchanged, so Eq. (S.72) continues to
hold. These results distinguish the two sources of improvement. Additional
waveform components increase the portion of the energy observable resolved
by the dynamics, whereas additional common invariants reduce the fluctuation
against which that resolved portion is compared. Neither operation changes
the charging process. In particular, if the scalar bound is already
saturated, no further increase of $W_{N}$ or decrease of $D_{B}^{\text{eff}}$
is possible under these common assumptions: any additional derivative or
invariant can only leave the corresponding bound unchanged.

\section{Two-level battery: explicit SLD-like operators and saturation at
arbitrary order}

We consider the resonant exchange model in Eq. (13) of the main text, with
the charger initially excited and the battery initially in its ground state.
Choosing the physical exchange coupling $g_{\text{ph}}$ as the
characteristic frequency gives $t=g_{\text{ph}}t_{\text{ph}}$, $H=\left. H_{%
\text{ph}}\right/ g_{\text{ph}}$, and $\omega _{0}=\left. \omega _{0,\text{ph%
}}\right/ g_{\text{ph}}$. All quantities below are dimensionless, and
derivatives are taken with respect to $t$. The reduced battery state remains
diagonal in a fixed energy basis, with a single independent population. This
property allows us to obtain the SLD-like operators at arbitrary order and
to establish explicitly that both waveform bounds are saturated. Unless
stated otherwise, we work within the open charging interval $0<t<\pi /2$,
where the reduced state is full rank. The endpoints are treated separately
because the existence of the higher-order operators changes when a
population vanishes. Tracing out the system of charger in Eq. (14) of the
main text gives%
\begin{align}
\rho _{B}\left( t\right) & =[1-p(t)]\left\vert 0\right\rangle \left\langle
0\right\vert +p(t)\left\vert 1\right\rangle \left\langle 1\right\vert  
\notag \\
& =\left( 
\begin{array}{cc}
1-p(t) & 0 \\ 
0 & p(t)%
\end{array}%
\right) ,  \tag{S.74}
\end{align}%
where $p(t)=\sin ^{2}t$ and all matrices are expressed in the ordered basis $%
\left\{ \left\vert 0\right\rangle ,\left\vert 1\right\rangle \right\} .$ The
two components of the joint state are correlated with orthogonal charger
states, so their cross terms vanish under the partial trace. The battery
therefore has no coherence in its energy basis, although the combined system
evolves unitarily. Its mixedness inside the charging interval originates
from entanglement with the charger, not environmental dissipation. Since the
basis in Eq. (S.74) is time independent, differentiation acts only on the
populations. Normalization requires the change in one population to be
compensated by the opposite change in the other, giving%
\begin{align}
\rho _{B}^{\left( n\right) }\left( t\right) & =p^{\left( n\right) }(t)\left(
\left\vert 1\right\rangle \left\langle 1\right\vert -\left\vert
0\right\rangle \left\langle 0\right\vert \right) ,  \notag \\
p^{\left( n\right) }(t)& =2^{n-1}\sin \left[ 2t+\frac{\left( n-1\right) \pi 
}{2}\right] ,\text{ }n\geq 1,  \tag{S.75}
\end{align}%
where $p^{\left( n\right) }(t)$ denotes the $n$th derivative of $p(t)$.
Equation (S.75) shows that all state derivatives are proportional to the
same traceless diagonal operator. Different orders describe different
temporal features of the population transfer, but they do not introduce
independent operator directions. This distinction will determine both the
rank of the information matrix and the saturation of the bounds. The first
two derivatives are%
\begin{align}
\rho _{B}^{\left( 1\right) }\left( t\right) & =\left( 
\begin{array}{cc}
-\sin \left( 2t\right)  & 0 \\ 
0 & \sin \left( 2t\right) 
\end{array}%
\right) ,  \notag \\
\rho _{B}^{\left( 2\right) }\left( t\right) & =\left( 
\begin{array}{cc}
-2\cos \left( 2t\right)  & 0 \\ 
0 & 2\cos \left( 2t\right) 
\end{array}%
\right) .  \tag{S.76}
\end{align}%
The first matrix gives the instantaneous population-transfer rate, while the
second determines whether that rate is increasing or decreasing. Their
traces with the battery Hamiltonian consequently give the charging power and
its ramp. Since $\rho _{B}$ and $\rho _{B}^{\left( n\right) }$ are diagonal
in the same basis, the Lyapunov equation $\rho _{B}^{\left( n\right)
}=\left. \left\{ \rho _{B},L^{\left( n\right) }\right\} \right/ 2$ is solved
by dividing each diagonal entry of $\rho _{B}^{\left( n\right) }$ by the
corresponding population. Both populations are strictly positive for $%
0<t<\pi /2$, yielding the unique Hermitian solution 
\begin{equation}
L^{\left( n\right) }=p^{\left( n\right) }(t)\left[ \frac{1}{p(t)}\left\vert
1\right\rangle \left\langle 1\right\vert -\frac{1}{1-p(t)}\left\vert
0\right\rangle \left\langle 0\right\vert \right] .  \tag{S.77}
\end{equation}%
For $n=1$, the diagonal entries of $L^{\left( 1\right) }$ are the
logarithmic time derivatives of the corresponding populations. For $n\geq 2$%
, $L^{\left( n\right) }$ represents the higher state derivative through the
Lyapunov equation, rather than a repeated time derivative of $L^{\left(
1\right) }$. Evaluating Eq. (S.77) for the first two derivative orders gives
the explicit expressions%
\begin{align}
L^{\left( 1\right) }& =-2\tan t\left\vert 0\right\rangle \left\langle
0\right\vert +2\cot t\left\vert 1\right\rangle \left\langle 1\right\vert , 
\notag \\
L^{\left( 2\right) }& =-\frac{2\cos (2t)}{\cos ^{2}t}\left\vert
0\right\rangle \left\langle 0\right\vert +\frac{2\cos (2t)}{\sin ^{2}t}%
\left\vert 1\right\rangle \left\langle 1\right\vert .  \tag{S.78}
\end{align}%
Both operators remain finite at every fixed time within $0<t<\pi /2$, where
both populations are strictly positive. At either endpoint, one population
vanishes, so these full-rank expressions cannot be applied directly; the
existence of the corresponding operators must instead be assessed from the
Lyapunov equation. At a fixed time, the operator in square brackets in Eq.
(S.77) is the same for all derivative orders; only the prefactor $p^{\left(
n\right) }(t)$ depends on $n$. Since $p^{\left( 1\right) }(t)=\sin (2t)>0$
within the interval,%
\begin{equation}
L^{\left( n\right) }=\frac{p^{\left( n\right) }(t)}{p^{\left( 1\right) }(t)}%
L^{\left( 1\right) },\text{ }L^{\left( 2\right) }=2\cot (2t)L^{\left(
1\right) }.  \tag{S.79}
\end{equation}%
All derivative operators therefore lie in the one-dimensional subspace
generated by $L^{\left( 1\right) }$. The proportionality coefficients depend
on time, so this is a statement about their alignment at each instant, not
their constancy during the evolution. A higher derivative may vanish without
changing the dimension of this subspace. For example, at $t=\pi /4$, $%
L^{\left( 2\right) }=0$, whereas $L^{\left( 1\right) }\neq 0$.

We next identify the invariant components that can be removed from $H_{B}$
without changing any waveform derivative. For the trajectory in Eq. (S.74),
the observables $\Phi =\left\{ I_{B},\sigma _{x},\sigma _{y}\right\} ,$ $%
\left\langle \Phi _{\mu },\Phi _{v}\right\rangle _{\rho _{B}}=\delta _{\mu
v},$ and $\left\langle \Phi _{\mu },L^{\left( n\right) }\right\rangle _{\rho
_{B}}=0,$ $n\geq 1,$ form an orthonormal collection of common invariants,
where $\sigma _{x}=\left\vert 0\right\rangle \left\langle 1\right\vert
+\left\vert 1\right\rangle \left\langle 0\right\vert $ and $\sigma
_{y}=-i\left\vert 0\right\rangle \left\langle 1\right\vert +i\left\vert
1\right\rangle \left\langle 0\right\vert .$ Their orthonormality follows
directly from the state-dependent inner product. Each has unit squared norm
because its square is the identity. The overlap between $\sigma _{x}$ and $%
\sigma _{y}$ vanishes by their anticommutation relation, while their
overlaps with the identity vanish since $\rho _{B}\left( t\right) $ is
diagonal. For $H_{B}=\omega _{0}\left\vert 1\right\rangle \left\langle
1\right\vert $, the energy overlaps are%
\begin{align}
\left\langle H_{B},I_{B}\right\rangle _{\rho _{B}}& =\omega _{0}p(t),  \notag
\\
\left\langle H_{B},\sigma _{x}\right\rangle _{\rho _{B}}& =\left\langle
H_{B},\sigma _{y}\right\rangle _{\rho _{B}}=0.  \tag{S.80}
\end{align}%
The identity overlap is the mean battery energy, whereas the other two
overlaps vanish because $H_{B}$ and $\rho _{B}$ are diagonal. Consequently,
only the identity component contributes to the invariant subtraction:%
\begin{align}
H_{B}^{\perp }& =H_{B}-\omega _{0}p(t)I_{B}  \notag \\
& =\omega _{0}\left[ -p(t)\left\vert 0\right\rangle \left\langle
0\right\vert +(1-p(t))\left\vert 1\right\rangle \left\langle 1\right\vert %
\right] .  \tag{S.81}
\end{align}%
Its diagonal entries are the deviations of the two energy levels from the
instantaneous mean. Including $\sigma _{x}$ and $\sigma _{y}$ in the
invariant set produces no additional reduction because they carry no overlap
with the energy observable. The subtraction in Eq. (S.81) is performed
locally in time to evaluate the bound; it does not change the physical
Hamiltonian or the charging dynamics. The waveform components remain
derivatives of Tr$\left[ \rho _{B}\left( t\right) H_{B}\right] $ with the
original time-independent $H_{B}$, rather than derivatives of an expectation
value involving $H_{B}^{\perp }\left( t\right) $. The corresponding
effective energy fluctuation is%
\begin{align}
D_{B}^{\text{eff}}& =\left\langle H_{B}^{\perp },H_{B}^{\perp }\right\rangle 
\notag \\
& =\omega _{0}^{2}p(t)(1-p(t))  \notag \\
& =\frac{\omega _{0}^{2}}{4}\sin ^{2}\left( 2t\right) .  \tag{S.82}
\end{align}%
The relation between this fluctuation and the first-order dynamics follows
by comparing Eqs. (S.77) and (S.81):%
\begin{equation}
H_{B}^{\perp }=\frac{\omega _{0}p(t)(1-p(t))}{p^{\left( 1\right) }(t)}%
L^{\left( 1\right) }.  \tag{S.83}
\end{equation}%
Hence, the energy observable remaining after invariant subtraction lies
entirely along the first-order dynamical direction, with no orthogonal
residual. This alignment is the origin of first-order scalar saturation. The
waveform derivatives follow from Eq. (S.75):%
\begin{align}
J_{n}& =\text{Tr}\left[ \rho _{B}^{\left( n\right) }H_{B}\right] =\omega
_{0}p^{\left( n\right) }(t),  \notag \\
\mathbf{J}_{B}^{\left( 2\right) }& =\left( 
\begin{array}{c}
P \\ 
R%
\end{array}%
\right) =\left( 
\begin{array}{c}
\omega _{0}\sin \left( 2t\right)  \\ 
2\omega _{0}\cos \left( 2t\right) 
\end{array}%
\right) .  \tag{S.84}
\end{align}%
Only the excited-state population contributes because the ground-state
energy is zero. The energy derivatives are therefore the corresponding
population derivatives multiplied by the transition energy. Since the
SLD-like operators are diagonal, they commute, and their symmetrized inner
product reduces to the expectation value of their product. Using Eq. (S.77),
we obtain%
\begin{equation}
\mathcal{I}_{mn}^{(N)}=\frac{p^{\left( m\right) }(t)p^{\left( n\right) }(t)}{%
p(t)(1-p(t))}.  \tag{S.85}
\end{equation}%
Every column of $I^{\left( N\right) }$ is therefore proportional to the same
vector of population derivatives. Since $p^{\left( 1\right) }(t)\neq 0$, the
matrix has rank exactly one for every $N\geq 1$, and is singular whenever $%
N>1$. This singularity expresses redundancy among derivative operators; it
is distinct from singularity of the density matrix, which remains full rank
throughout the interval. Substituting $p(t)=\sin ^{2}t$, $p^{\left( 1\right)
}(t)=\sin \left( 2t\right) $, and $p^{\left( 2\right) }(t)=2\cos (2t)$ into
Eq. (S.85) gives the second-order information matrix%
\begin{equation}
\mathcal{I}^{(2)}=\left( 
\begin{array}{cc}
4 & 8\cot \left( 2t\right)  \\ 
8\cot \left( 2t\right)  & 16\cot ^{2}\left( 2t\right) 
\end{array}%
\right) .  \tag{S.86}
\end{equation}%
Combining the explicit SLD-like operators, energy observable, and waveform
derivatives gives%
\begin{equation}
L^{\left( n\right) }=\frac{p^{\left( n\right) }(t)}{\omega _{0}p(t)(1-p(t))}%
H_{B}^{\perp }=\frac{J_{n}}{D_{B}^{\text{eff}}}H_{B}^{\perp },  \tag{S.87}
\end{equation}%
which is precisely the condition for complete matrix equality: each
derivative operator, rather than merely one linear combination, is
proportional to $H_{B}^{\perp }$ with the required coefficient. The
alignment with $H_{B}^{\perp }$ is essential. Rank one alone would establish
only that the derivative operators are mutually collinear; it would not
exclude an energy-observable component orthogonal to their common direction.
Equations (S.83) and (S.87) show that no such component remains in this
model. Complete matrix equality can be verified explicitly by substituting
the effective energy fluctuation from Eq. (S.82) and the information matrix
from Eq. (S.85). Using $J_{n}=\omega _{0}p^{\left( n\right) }(t)$, we find
that each matrix element of $D_{B}^{\text{eff}}\mathcal{I}^{(N)}$ equals the
corresponding product of waveform derivatives:%
\begin{align}
\left( D_{B}^{\text{eff}}\mathcal{I}^{(N)}\right) _{mn}& =\omega
_{0}^{2}p(t)(1-p(t))\frac{p^{\left( m\right) }(t)p^{\left( n\right) }(t)}{%
p(t)(1-p(t))}  \notag \\
& =J_{m}J_{n}  \notag \\
& =\left( \mathbf{J}_{B}^{\left( N\right) }\left( \mathbf{J}_{B}^{\left(
N\right) }\right) ^{\text{T}}\right) _{mn}.  \tag{S.88}
\end{align}%
For $N=2$, the waveform vector is $\mathbf{J}_{B}^{\left( 2\right) }=(P,R)^{%
\text{T}}$, and substituting $P=\omega _{0}\sin (2t)$ and $R=2\omega
_{0}\cos (2t)$ yields the following explicit matrix equality:%
\begin{align}
D_{B}^{\text{eff}}\mathcal{I}^{(2)}& =\omega _{0}^{2}\left( 
\begin{array}{cc}
\sin ^{2}\left( 2t\right)  & 2\sin (2t)\cos \left( 2t\right)  \\ 
2\sin (2t)\cos \left( 2t\right)  & 4\cos ^{2}\left( 2t\right) 
\end{array}%
\right)   \notag \\
& =\left( 
\begin{array}{cc}
P^{2} & PR \\ 
PR & R^{2}%
\end{array}%
\right)   \notag \\
& =\mathbf{J}_{B}^{\left( 2\right) }\left( \mathbf{J}_{B}^{\left( 2\right)
}\right) ^{\text{T}}.  \tag{S.89}
\end{align}%
To verify waveform bound saturation, we use the Moore--Penrose pseudoinverse
when $N>1$. Equation (S.85) shows that the range of $\mathcal{I}^{(N)}$ is
generated by the vector of population derivatives, while Eq. (S.84) shows
that $\mathbf{J}_{B}^{\left( N\right) }$ is proportional to that same
vector. Thus, the waveform satisfies the range condition required for the
singular-matrix scalar bound. Since $\mathcal{I}^{(N)}$ is a real symmetric
positive semidefinite matrix of rank one, it has a single positive
eigenvalue, denoted by $\lambda _{N}$, while all remaining eigenvalues are
zero. Its trace therefore equals $\lambda _{N}$, and summing the diagonal
entries in Eq. (S.85) gives%
\begin{align}
\lambda _{N}& =\text{Tr}\left( \mathcal{I}^{(N)}\right)   \notag \\
& =\sum_{k=1}^{N}\mathcal{I}_{kk}^{(N)}  \notag \\
& =\frac{1}{p(t)(1-p(t))}\sum_{k=1}^{N}\left( p^{\left( k\right) }(t)\right)
^{2}.  \tag{S.90}
\end{align}%
The Moore--Penrose pseudoinverse retains the eigenvectors of $\mathcal{I}%
^{(N)}$, replaces its nonzero eigenvalue $\lambda _{N}$ by $1/\lambda _{N}$,
and leaves the zero eigenvalues unchanged. For the present rank-one matrix,
this is achieved by dividing $\mathcal{I}^{(N)}$ by $\lambda _{N}^{2}$: its
positive eigenvalue becomes $\lambda _{N}/\lambda _{N}^{2}=1/\lambda _{N}$,
while every zero eigenvalue remains zero. Substituting the expressions for $%
\mathcal{I}_{mn}^{(N)}$ and $\lambda _{N}$ then yields%
\begin{align}
\left( \mathcal{I}^{(N)}\right) ^{+}& =\frac{\mathcal{I}^{(N)}}{\lambda
_{N}^{2}},  \notag \\
\left[ \left( \mathcal{I}^{(N)}\right) ^{+}\right] _{mn}& =\frac{\mathcal{I}%
_{mn}^{(N)}}{\lambda _{N}^{2}}  \notag \\
& =\frac{p^{\left( m\right) }(t)p^{\left( n\right) }(t)}{p(t)(1-p(t))}\times 
\frac{\left[ p(t)(1-p(t))\right] ^{2}}{\left[ \sum\limits_{k}^{N}\left(
p^{\left( k\right) }(t)\right) ^{2}\right] ^{2}}  \notag \\
& =\frac{p(t)(1-p(t))}{\left[ \sum\limits_{k}^{N}\left( p^{\left( k\right)
}(t)\right) ^{2}\right] ^{2}}p^{\left( m\right) }(t)p^{\left( n\right) }(t).
\tag{S.91}
\end{align}%
The pseudoinverse is therefore well defined for every finite $N\geq 1$,
including times at which individual higher-order derivatives vanish. We now
evaluate $W_{N}$, the left-hand side of the scalar waveform bound, by
substituting $J_{n}=\omega _{0}p^{\left( n\right) }(t)$ and the
pseudoinverse given in Eq. (S.91)%
\begin{align}
W_{N}& =\sum_{m,n=1}^{N}J_{m}\left[ \left( \mathcal{I}^{(N)}\right) ^{+}%
\right] _{mn}J_{n}  \notag \\
& =\omega _{0}^{2}p(t)(1-p(t))\frac{\sum\limits_{m,n}^{N}\left[ p^{\left(
m\right) }(t)\right] ^{2}\left[ p^{\left( n\right) }(t)\right] ^{2}}{\left[
\sum\limits_{k}^{N}\left( p^{\left( k\right) }(t)\right) ^{2}\right] ^{2}} 
\notag \\
& =\omega _{0}^{2}p(t)(1-p(t))  \notag \\
& =D_{B}^{\text{eff}}.  \tag{S.92}
\end{align}%
The double sum in the numerator factorizes into the square of the single sum
in the denominator. Their cancellation establishes scalar saturation for
every finite derivative order. This calculation agrees with the general
saturation criterion. Equation (S.83) expresses $H_{B}^{\perp }$ as a
multiple of $L^{\left( 1\right) }$, so the first-order operator alone
satisfies the scalar saturation condition. Since every higher-order operator
is also proportional to $L^{\left( 1\right) }$, as shown in Eq. (S.79),
including additional derivatives introduces no independent operator
direction, and the scalar quantity remains equal to $D_{B}^{\text{eff}}$ at
every finite order:%
\begin{equation}
W_{1}=W_{2}=\cdots W_{N}=D_{B}^{\text{eff}}.  \tag{S.93}
\end{equation}%
For this charging process, the scalar bound is already saturated when only
the instantaneous power is included, giving $W_{1}=D_{B}^{\text{eff}}$. The
ramp still indicates whether the power is increasing or decreasing, while
higher derivatives describe further changes in its time dependence. However,
their SLD-like operators are all proportional to $L^{\left( 1\right) }$, so
including these derivatives leaves $W_{N}=W_{1}$ and does not further
tighten the scalar bound. For this model, saturation of the power bound
means that the actual power equals its instantaneous upper bound, not that
it takes its largest value throughout the charging stroke. Indeed, $\sqrt{%
D_{B}^{\text{eff}}I_{11}}=\omega _{0}\sin \left( 2t\right) =P$ for every $%
0<t<\pi /2$, whereas the maximum power $P=\omega _{0}$ is reached only at $%
t=\pi /4$. Equation (S.93) therefore describes equality with a
time-dependent bound, including times at which the power is below its peak.
For $N=2,$ the relation $L^{\left( 2\right) }=2\cot \left( 2t\right)
L^{\left( 1\right) }$ shows that the second-order operator is completely
determined by the first-order operator at each time. Substituting the
information-matrix entries and the explicit expressions for $P$ and $R$, we
obtain the $R_{\text{res}}\equiv R-\frac{I_{12}}{I_{11}}P=0$ and the
conditional information $I_{2|1}=I_{22}-\frac{I_{12}^{2}}{I_{11}}=0.$ The
time dependence of the power and ramp also gives a simple geometric
representation of the charging process. Substituting $P=\omega _{0}\sin
\left( 2t\right) $ and $R=2\omega _{0}\cos \left( 2t\right) $ yields%
\begin{equation}
\frac{P^{2}}{\omega _{0}^{2}}+\frac{R^{2}}{4\omega _{0}^{2}}=1.  \tag{S.94}
\end{equation}%
During the first charging stroke, the point $\left( \left. R\right/ \omega
_{0},\left. P\right/ \omega _{0}\right) $ moves along the upper half of the
ellipse in Eq. (S.94), from $(2,0)$ through $(0,1)$ to $(-2,0)$, with the
endpoint coordinates understood as limits from within the charging interval.
Before $t=\pi /4$, the ramp is positive and the power increases; afterward,
the ramp is negative and the power decreases. Times symmetrically placed
around $t=\pi /4$ therefore have the same power but opposite ramps, showing
how the ramp distinguishes two stages that cannot be distinguished by the
instantaneous power alone. The ellipse describes the actual power and ramp
as time varies, whereas the waveform bound constrains their possible
combinations at a specified time. At each interior time, the rank-one
information matrix requires $R=2\cot \left( 2t\right) P$, so the power and
ramp cannot vary independently. This linear relation changes during
charging: for example, it becomes $R=2P$ at $t=\pi /8$ and $R=-2P$ at $%
t=3\pi /8$. Consequently, the actual waveform points need not lie on a
single fixed line, even though each point satisfies the linear relation at
its corresponding time. Equation (S.94) thus represents a trajectory through
different times, not the region permitted by the bound at one fixed time.
The rank-one structure arises because the reduced state remains diagonal in
a fixed basis and changes only through the transfer of population between
the two levels. At any fixed interior time, all SLD-like operators are
proportional to the same operator, which is also proportional to $%
H_{B}^{\perp }$; this alignment accounts for saturation at every finite
derivative order. These conclusions concern the present charging process
rather than two-level batteries in general, since other trajectories can
involve changing coherences and generate independent derivative operators
whenever the corresponding Lyapunov equations admit solutions. At the
charging endpoints, the battery occupies a single energy level: $\rho
_{B}\left( 0\right) =\left\vert 0\right\rangle \left\langle 0\right\vert $
and $\rho _{B}\left( \pi /2\right) =\left\vert 1\right\rangle \left\langle
1\right\vert $. The expressions for $L^{\left( n\right) }$ obtained inside
the charging interval contain the population denominators $p(t)$ and $1-p(t)$%
, one of which vanishes at each endpoint. These expressions therefore cannot
be applied directly there, and the existence of finite SLD-like operators
must be checked from the defining Lyapunov equations. Throughout the
following discussion, endpoint derivatives are obtained by differentiating
the exchange trajectory $p(t)=\sin ^{2}t$ and then evaluating the result at
the endpoint, equivalently by taking limits of the interior derivatives.
They are not derivatives across an abrupt switching event. Since $p^{\left(
1\right) }(t)=\sin \left( 2t\right) $ and $p^{\left( 2\right) }(t)=2\cos
\left( 2t\right) $, the first two state derivatives at the endpoints are%
\begin{align}
\rho _{B}^{\left( 1\right) }\left( 0\right) & =\rho _{B}^{\left( 1\right)
}\left( \pi /2\right) =0,  \notag \\
\rho _{B}^{\left( 2\right) }\left( 0\right) & =2\left\vert 1\right\rangle
\left\langle 1\right\vert -2\left\vert 0\right\rangle \left\langle
0\right\vert ,  \notag \\
\rho _{B}^{\left( 2\right) }\left( \pi /2\right) & =2\left\vert
0\right\rangle \left\langle 0\right\vert -2\left\vert 1\right\rangle
\left\langle 1\right\vert .  \tag{S.95}
\end{align}%
Thus, the first derivative vanishes at both endpoints, but the second
derivative does not. At the beginning of charging, $E_{B}\left( t\right)
=\omega _{0}\sin ^{2}t=\omega _{0}t^{2}+O\left( t^{4}\right) $, so the power
starts from zero with a positive ramp, $P\left( 0\right) =0$ and $R\left(
0\right) =2\omega _{0}$. At complete charging, the power again vanishes, but
its ramp is negative, $R\left( \pi /2\right) =-2\omega _{0}$. Zero
instantaneous power therefore does not imply zero curvature of the
stored-energy curve. To determine whether these second derivatives admit an
SLD-like representation, we examine their matrix elements within the
unoccupied subspace. At $t=0$, the unoccupied level is $\left\vert
1\right\rangle $, whereas at $t=\pi /2$ it is $\left\vert 0\right\rangle $;
the corresponding kernel projectors are therefore $\Pi _{0}\left( 0\right)
=\left\vert 1\right\rangle \left\langle 1\right\vert $ and $\Pi _{0}\left(
\pi /2\right) =\left\vert 0\right\rangle \left\langle 0\right\vert $.
Applying these projectors to Eq. (S.95) gives%
\begin{align}
\Pi _{0}\left( 0\right) \rho _{B}^{\left( 2\right) }\left( 0\right) \Pi
_{0}\left( 0\right) & =2\left\vert 1\right\rangle \left\langle 1\right\vert
\neq 0,  \notag \\
\Pi _{0}\left( \pi /2\right) \rho _{B}^{\left( 2\right) }\left( \pi
/2\right) \Pi _{0}\left( \pi /2\right) & =2\left\vert 0\right\rangle
\left\langle 0\right\vert \neq 0.  \tag{S.96}
\end{align}%
For any finite $L^{\left( 2\right) }$, however, the same projection of the
right-hand side of the Lyapunov equation vanishes%
\begin{align}
\Pi _{0}\frac{\left\{ \rho _{B},L^{\left( 2\right) }\right\} }{2}\Pi _{0}& =%
\frac{1}{2}\Pi _{0}\rho _{B}L^{\left( 2\right) }\Pi _{0}+\frac{1}{2}\Pi
_{0}L^{\left( 2\right) }\rho _{B}\Pi _{0}  \notag \\
& =0,  \tag{S.97}
\end{align}%
since $\Pi _{0}\rho _{B}=\rho _{B}\Pi _{0}=0.$ The two sides of the defining
equation therefore cannot agree. At $t=0$, for example, the excited-state
diagonal entry of the anticommutator is necessarily zero, whereas the
corresponding entry of $\rho _{B}^{\left( 2\right) }\left( 0\right) $ equals
two. The same contradiction occurs for the ground-state entry at $t=\pi /2$.
Neither endpoint therefore admits a finite second-order SLD-like operator,
even though the state derivative and power ramp remain well defined. The
first-order equation behaves differently because $\rho _{B}^{\left( 1\right)
}=0$ at both endpoints. It admits the canonical solution $L^{\left( 1\right)
}=0$, giving pointwise first-order information equal to zero, rather than
the interior limiting value of four. Any freedom to add a kernel-supported
operator leaves the state-dependent norm unchanged, so the endpoint
information is zero for every finite solution of the first-order SLD
equation. The first-order bounds are consequently saturated trivially at the
endpoints, with the scalar bound interpreted through the pseudoinverse.

\section{Three-level battery with a dark state}

We consider the Hamiltonian in Eq. (21) of the main text and use the same
dimensionless variables throughout. The charger is initially prepared in $%
\left\vert \psi _{A}\right\rangle =\sum\nolimits_{k=0}^{2}\gamma
_{k}\left\vert k\right\rangle _{A}$, with $\sum\nolimits_{k}\left\vert
\gamma _{k}\right\vert ^{2}=1$, while the battery occupies the zero-energy
mixture $\rho _{B}=q\Pi _{D}+s\Pi _{G},$ where $0<q<1$ and $s=1-q$. The
initial battery state is an incoherent mixture of the dark state $\left\vert
D\right\rangle _{B}$ and the bright ground state $\left\vert G\right\rangle
_{B}$. Since the interaction Hamiltonian does not couple the dark state to
the active subspace spanned by $\left\vert E\right\rangle _{B}$ and $%
\left\vert G\right\rangle _{B}$, these two components evolve independently.
Consequently, the joint state at any time can be written as%
\begin{equation}
\rho _{AB}=q\left\vert \Psi _{D}\left( t\right) \right\rangle \left\langle
\Psi _{D}\left( t\right) \right\vert +s\left\vert \Psi _{a}\left( t\right)
\right\rangle \left\langle \Psi _{a}\left( t\right) \right\vert ,  \tag{S.98}
\end{equation}%
where $\left\vert \Psi _{D}\left( t\right) \right\rangle $ and $\left\vert
\Psi _{a}\left( t\right) \right\rangle $ are the joint states evolved from $%
\left\vert \psi _{A}\right\rangle \otimes \left\vert D\right\rangle _{B}$
and $\left\vert \psi _{A}\right\rangle \otimes \left\vert G\right\rangle _{B}
$, respectively. When the battery is initially in $\left\vert D\right\rangle
_{B}$, the interaction has no effect, and the battery remains in this
zero-energy state while the charger evolves under $H_{A}$. Each charger
amplitude therefore acquires the phase associated with its free energy. When
the battery is initially in $\left\vert G\right\rangle _{B}$, the
interaction couples $\left\vert 1,G\right\rangle $ to $\left\vert
0,E\right\rangle $ with strength $\kappa _{1}$, and $\left\vert
2,G\right\rangle $ to $\left\vert 1,E\right\rangle $ with strength $\kappa
_{2}$. The state $\left\vert 0,G\right\rangle $ remains unchanged since it
has zero energy and is not coupled to any other state. These evolutions give%
\begin{align}
\left\vert \Psi _{D}\left( t\right) \right\rangle & =\left( \gamma
_{0}\left\vert 0\right\rangle _{A}+\gamma _{1}e^{-i\omega _{0}t}\left\vert
1\right\rangle _{A}+\gamma _{2}e^{-2i\omega _{0}t}\left\vert 2\right\rangle
_{A}\right) \otimes \left\vert D\right\rangle _{B},  \notag \\
\left\vert \Psi _{a}\left( t\right) \right\rangle & =\gamma _{0}\left\vert
0,G\right\rangle +\gamma _{1}e^{-i\omega _{0}t}\left[ \cos \left( \kappa
_{1}t\right) \left\vert 1,G\right\rangle -i\sin \left( \kappa _{1}t\right)
\left\vert 0,E\right\rangle \right]   \notag \\
& +\gamma _{2}e^{-2i\omega _{0}t}\left[ \cos \left( \kappa _{2}t\right)
\left\vert 2,G\right\rangle -i\sin \left( \kappa _{2}t\right) \left\vert
1,E\right\rangle \right] .  \tag{S.99}
\end{align}%
Taking the partial trace of Eq. (S.98) over the charger gives the reduced
battery state. In the ordered basis $\left\{ \left\vert D\right\rangle
_{B},\left\vert E\right\rangle _{B},\left\vert G\right\rangle _{B}\right\} $%
, it reads%
\begin{align}
\rho _{B}\left( t\right) & =\left( 
\begin{array}{ccc}
q & 0 & 0 \\ 
0 & sp\left( t\right)  & s\chi \left( t\right)  \\ 
0 & s\chi ^{\ast }\left( t\right)  & s\left[ 1-p\left( t\right) \right] 
\end{array}%
\right)   \notag \\
& =\left[ q\right] \oplus s\rho _{a}\left( t\right) ,  \tag{S.100}
\end{align}%
where 
\begin{align}
p\left( t\right) & =\left\vert \gamma _{1}\right\vert ^{2}\sin ^{2}\left(
\kappa _{1}t\right) +\left\vert \gamma _{2}\right\vert ^{2}\sin ^{2}\left(
\kappa _{2}t\right) ,  \notag \\
\chi \left( t\right) & =-ie^{-i\omega _{0}t}\left[ \gamma _{1}\gamma
_{0}^{\ast }\sin \left( \kappa _{1}t\right) +\gamma _{2}\gamma _{1}^{\ast
}\sin \left( \kappa _{2}t\right) \cos \left( \kappa _{1}t\right) \right] , 
\notag \\
\rho _{a}\left( t\right) & =\left( 
\begin{array}{cc}
p\left( t\right)  & \chi \left( t\right)  \\ 
\chi ^{\ast }\left( t\right)  & 1-p\left( t\right) 
\end{array}%
\right) .  \tag{S.101}
\end{align}%
Since $H_{B}=\omega _{0}\Pi _{E}$, only the excited-state population
contributes to the battery energy, giving $E_{B}\left( t\right) =s\omega
_{0}p\left( t\right) $. The waveform components are therefore obtained by
differentiating $p\left( t\right) $, with the constant factor $s\omega _{0}$
converting population derivatives into energy derivatives. Using $\sin
^{2}\left( \kappa _{j}t\right) =\left. \left[ 1-\cos \left( 2\kappa
_{j}t\right) \right] \right/ 2$, we obtain%
\begin{align}
J_{n}\left( t\right) & =s\omega _{0}p^{\left( n\right) }\left( t\right) , 
\notag \\
p^{\left( n\right) }\left( t\right) & =-\frac{1}{2}\sum\limits_{j=1}^{2}%
\left\vert \gamma _{j}\right\vert ^{2}\left( 2\kappa _{j}\right) ^{n}\cos
\left( 2\kappa _{j}t+\frac{n\pi }{2}\right) .  \tag{S.102}
\end{align}%
Setting $n=1$ and $n=2$ recovers the instantaneous charging power and its
ramp in Eq. (26) of the main text, while higher values of $n$ give the
remaining waveform components. The conserved dark-state population provides
additional information that can tighten the waveform bound without changing
the charging process. Specifically, the expectation value of $\Pi _{D}$
remains equal to $q$, so all its time derivatives vanish. To connect this
conservation law with the operator geometry, we use the Lyapunov equation to
write, for any time-independent Hermitian observable $A$, $\left\langle
A,L^{\left( n\right) }\right\rangle _{\rho _{B}}=$Tr$(A\rho _{B}^{\left(
n\right) }).$ Applying this relation to the identity operator and the
dark-state projector gives%
\begin{align}
\left\langle I_{B},L^{\left( n\right) }\right\rangle _{\rho _{B}}& =\frac{%
d^{n}}{dt^{n}}\text{Tr}\rho _{B}=0,  \notag \\
\left\langle \Pi _{D},L^{\left( n\right) }\right\rangle _{\rho _{B}}& =\frac{%
d^{n}}{dt^{n}}\text{Tr}\left( \Pi _{D}\rho _{B}\right) =\frac{d^{n}q}{dt^{n}}%
=0.  \tag{S103}
\end{align}%
Thus, both $I_{B}$ and $\Pi _{D}$ are orthogonal to every derivative
operator for which the Lyapunov equation admits a solution. Subtracting any
linear combination of these observables from $H_{B}$ therefore leaves its
overlaps with the derivative operators, and hence all waveform components $%
J_{n}$, unchanged. Although $I_{B}$ and $\Pi _{D}$ satisfy these invariance
conditions, they are not mutually orthogonal since $\left\langle I_{B},\Pi
_{D}\right\rangle _{\rho _{B}}=q$. We therefore subtract the identity
component from $\Pi _{D}$ and normalize the remainder, obtaining%
\begin{equation}
\Phi _{1}=I_{B},\text{ }\Phi _{2}=\frac{\Pi _{D}-qI_{B}}{\sqrt{qs}}. 
\tag{S104}
\end{equation}%
The subtraction ensures $\left\langle I_{B},\Pi _{D}-qI_{B}\right\rangle
_{\rho _{B}}$=$0$, while the normalization follows from $\left\Vert \Pi
_{D}-qI_{B}\right\Vert _{\rho _{B}}^{2}=q-q^{2}=qs.$ Together with $%
\left\Vert I_{B}\right\Vert _{\rho _{B}}^{2}=1$, these relations establish
that $\Phi _{1}$ and $\Phi _{2}$ form an orthonormal invariant pair for $%
0<q<1$. The projection of $H_{B}$ onto $\Phi _{1}$ is its mean energy, $%
E_{B}\left( t\right) =s\omega _{0}p\left( t\right) $. To evaluate the second
projection, we note that $H_{B}\Pi _{D}=\Pi _{D}H_{B}=0$, since the dark
state has zero energy. The two projection coefficients are consequently%
\begin{align}
\left\langle H_{B},\Phi _{1}\right\rangle _{\rho _{B}}& =s\omega _{0}p\left(
t\right) ,\text{ }  \notag \\
\left\langle H_{B},\Phi _{2}\right\rangle _{\rho _{B}}& =\frac{0-qs\omega
_{0}p\left( t\right) }{\sqrt{qs}}=-\omega _{0}\sqrt{qs}p\left( t\right) . 
\tag{S105}
\end{align}%
Subtracting these projections from $H_{B}$ yields the invariant-reduced
Hamiltonian $H_{B}^{\perp }$ and the effective battery-energy fluctuation $%
D_{B}^{\text{eff}}$ 
\begin{align}
H_{B}^{\perp }& =H_{B}-\sum\limits_{\mu =1}^{2}\left\langle H_{B},\Phi _{\mu
}\right\rangle _{\rho _{B}}\Phi _{\mu }  \notag \\
& =H_{B}-s\omega _{0}p\left( t\right) I_{B}+\omega _{0}p\left( t\right)
\left( \Pi _{D}-qI_{B}\right)   \notag \\
& =\omega _{0}\left[ \left( 1-p\left( t\right) \right) \Pi _{E}-p\left(
t\right) \Pi _{G}\right] ,  \notag \\
D_{B}^{\text{eff}}& =\left\langle H_{B}^{\perp },H_{B}^{\perp }\right\rangle 
\notag \\
& =s\omega _{0}^{2}p\left( t\right) \left( 1-p\left( t\right) \right) . 
\tag{S106}
\end{align}%
For comparison, the variance of the Hamiltonian $H_{B}$ is given by%
\begin{align}
\left( \Delta H_{B}\right) ^{2}& =s\omega _{0}^{2}p\left( t\right)
-s^{2}\omega _{0}^{2}p\left( t\right) ^{2}  \notag \\
& =D_{B}^{\text{eff}}+qs\omega _{0}^{2}p\left( t\right) ^{2}.  \tag{S.107}
\end{align}%
The additional term $qs\omega _{0}^{2}p\left( t\right) ^{2}$ arises from the
difference between the zero energy of the dark state and the mean energy $%
\omega _{0}p\left( t\right) $ of the normalized active state $\rho
_{a}\left( t\right) $, which occur with fixed probabilities $q$ and $s$,
respectively. Equation (S.103) shows that the conserved dark-state projector
is orthogonal to every included derivative operator. Incorporating this
invariant into the projection therefore removes $qs\omega _{0}^{2}p\left(
t\right) ^{2}$ from the ordinary energy variance while preserving all
waveform components $J_{n}$. This procedure modifies only the auxiliary
observable used to evaluate the bound, leaving the physical Hamiltonian and
the charging dynamics unchanged.

To evaluate the dynamical information matrix, we first solve the Lyapunov
equations for the reduced battery state. Since $q$ and $s$ are constant,
differentiating $\rho _{B}=\left[ q\right] \oplus s\rho _{a}$ affects only $%
\rho _{a}$, leaving all matrix elements involving the dark state equal to
zero. When $\rho _{a}$ is full rank, $q,s>0$ ensure that $\rho _{B}\left(
t\right) $ is also full rank, so each Lyapunov equation has a unique
Hermitian solution. The corresponding SLD-like operator likewise has no
matrix elements involving $\left\vert D\right\rangle _{B}$, and its
remaining matrix elements are determined by the two-dimensional Lyapunov
equation for $\rho _{a}$%
\begin{align}
\rho _{B}^{\left( n\right) }& =\left[ 0\right] \oplus s\rho _{a}^{\left(
n\right) },  \notag \\
L^{\left( n\right) }& =\left[ 0\right] \oplus L_{a}^{\left( n\right) }, 
\notag \\
\rho _{a}^{\left( n\right) }& =\frac{1}{2}\left\{ \rho _{a},L_{a}^{\left(
n\right) }\right\} ,  \tag{S.108}
\end{align}%
where $\left[ 0\right] $ denotes the one-dimensional zero block associated
with $\left\vert D\right\rangle _{B}$, and $L_{a}^{\left( n\right) }$ acts
on the subspace spanned by $\left\vert E\right\rangle _{B}$ and $\left\vert
G\right\rangle _{B}$. Substituting this block form into the full Lyapunov
equation gives $s\rho _{a}^{\left( n\right) }=\left. s\left\{ \rho
_{a},L_{a}^{\left( n\right) }\right\} \right/ 2$, from which the common
factor $s$ cancels. Thus, $L_{a}^{\left( n\right) }$ is determined by the
normalized state $\rho _{a}\left( t\right) $ and its derivatives,
independently of the probability $s$ assigned to that state. To solve the
remaining two-dimensional equation, we expand both operators in the identity
and Pauli matrices%
\begin{align}
\rho _{a}& =\frac{1}{2}\left( I_{a}+\mathbf{r\cdot \sigma }\right) ,  \notag
\\
L_{a}^{\left( n\right) }& =a_{n}I_{a}+\mathbf{b}_{n}\cdot \mathbf{\sigma ,} 
\notag \\
\mathbf{r}& \mathbf{=}(2\text{Re}\chi ,-2\text{Im}\chi ,2p-1)^{\text{T}}, 
\tag{S.109}
\end{align}%
where $a_{n}$ is a real scalar multiplying the identity operator, while $%
\mathbf{b}_{n}=(b_{n,x},b_{n,y},b_{n,z})^{\text{T}}$ contains the
coefficients of the three Pauli matrices, so that $\mathbf{b}_{n}\cdot 
\mathbf{\sigma =}b_{n,x}\sigma _{x}+b_{n,y}\sigma _{y}+b_{n,z}\sigma _{z}$.
These coefficients are real since $L_{a}^{\left( n\right) }$ is Hermitian,
and they are determined by the Lyapunov equation for the $n$th state
derivative. Using the anticommutation relations of the Pauli matrices, $%
\left\{ \sigma _{j},\sigma _{k}\right\} =2\delta _{jk}I_{a}$, we obtain%
\begin{align}
& \frac{1}{2}\left\{ \rho _{a},L_{a}^{\left( n\right) }\right\}   \notag \\
& =\frac{1}{2}\left[ \left( a_{n}+\mathbf{r\cdot b}_{n}\right) I_{a}+\left( 
\mathbf{b}_{n}+a_{n}\mathbf{r}\right) \cdot \mathbf{\sigma }\right] . 
\tag{S.110}
\end{align}%
Since $\rho _{a}$ remains normalized, its $n$th derivative has zero trace
and can be written as $\rho _{a}^{\left( n\right) }=\mathbf{r}^{\left(
n\right) }\cdot \mathbf{\sigma }/2$. The identity coefficient in Eq. (S.110)
must therefore vanish, while the three Pauli coefficients must reproduce the
components of $\mathbf{r}^{\left( n\right) }$, giving%
\begin{equation}
a_{n}+\mathbf{r\cdot b}_{n}=0,\text{ }\mathbf{b}_{n}+a_{n}\mathbf{r=r}%
^{\left( n\right) }.  \tag{S.111}
\end{equation}%
Substituting $\mathbf{b}_{n}=\mathbf{r}^{\left( n\right) }-a_{n}\mathbf{r}$
into the first equation yields $a_{n}(1-\left\vert \mathbf{r}\right\vert
^{2})=-\mathbf{r\cdot r}^{\left( n\right) }$, from which%
\begin{align}
a_{n}& =-\frac{\mathbf{r\cdot r}^{\left( n\right) }}{1-\left\vert \mathbf{r}%
\right\vert ^{2}},  \notag \\
\mathbf{b}_{n}& =\mathbf{r}^{\left( n\right) }+\frac{\mathbf{r\cdot r}%
^{\left( n\right) }}{1-\left\vert \mathbf{r}\right\vert ^{2}}\mathbf{r.} 
\tag{S.112}
\end{align}%
These coefficients determine $L_{a}^{\left( n\right) }$ directly from the
Bloch vector and its $n$th time derivative. The full-rank condition $%
1-\left\vert \mathbf{r}\right\vert ^{2}>0$ ensures that the solution is well
defined for every finite derivative order for which $\rho _{a}^{\left(
n\right) }$ exists. To evaluate the information matrix, we use the Lyapunov
equation and cyclicity of the trace to replace an inner product between two
SLD-like operators by $\left\langle L^{\left( m\right) },L^{\left( n\right)
}\right\rangle _{\rho _{B}}=$Tr$\left( \rho _{B}^{\left( m\right) }L^{\left(
n\right) }\right) .$ The block structure in Eq. (S.108) reduces this trace
to $s$Tr$\left( \rho _{a}^{\left( m\right) }L_{a}^{\left( n\right) }\right) $%
. We consequently obtain the information matrix in Eq. (25) of the main text 
\begin{align}
\mathcal{I}_{mn}^{(N)}& =s\text{Tr}\left( \rho _{a}^{\left( m\right)
}L_{a}^{\left( n\right) }\right)   \notag \\
& =s\left[ \mathbf{r}^{\left( m\right) }\cdot \mathbf{r}^{\left( n\right) }+%
\frac{\left( \mathbf{r\cdot r}^{\left( m\right) }\right) \left( \mathbf{%
r\cdot r}^{\left( n\right) }\right) }{1-\left\vert \mathbf{r}\right\vert ^{2}%
}\right] .  \tag{S.113}
\end{align}%
Unlike the energy derivatives in Eq. (S.102), which depend only on the
excited-state population, the dynamical information matrix also depends on
the coherence $\chi \left( t\right) $ and its time derivatives through the
first two components of the Bloch vector. Consequently, two charging
processes with identical stored-energy curves can have different dynamical
information matrices.

To derive the saturation ratios displayed in Fig. 2 of the main text, we
consider $\omega _{0}=1$, $\kappa _{1}=1,$ $\kappa _{2}=2$, and $\left(
\gamma _{0},\gamma _{1},\gamma _{2}\right) =\left. \left( 1,2,1\right)
\right/ \sqrt{6}$. These parameters are retained throughout the remainder of
this section, while the dark-state population $q$ remains arbitrary within $%
0<q<1$. During the first charging interval, $0<t<\pi /2$, the variable $%
x=\sin ^{2}t$ increases monotonically from zero to one, providing a
convenient parametrization of the charging process. Substituting the chosen
parameters into Eq. (S.101) gives the excited-state population and coherence
of the normalized state $\rho _{a}\left( t\right) $%
\begin{align}
p\left( t\right) & =\frac{2}{3}x\left( 2-x\right) ,  \notag \\
\chi \left( t\right) & =-\left( 1-\frac{2}{3}x\right) \left[ x+i\sqrt{%
x\left( 1-x\right) }\right] .  \tag{S.114}
\end{align}%
Since the actual excited-state population of the battery is $sp\left(
t\right) $, the stored energy, instantaneous charging power, and power ramp
are respectively given by%
\begin{align}
E_{B}\left( t\right) & =s\left[ \frac{2}{3}\sin ^{2}t+\frac{1}{6}\sin
^{2}\left( 2t\right) \right] ,  \notag \\
P\left( t\right) & =\frac{8s}{3}\sin t\cos ^{3}t,  \notag \\
R\left( t\right) & =\frac{8s}{3}\cos ^{2}t\left( 1-4\sin ^{2}t\right) . 
\tag{S.115}
\end{align}%
The instantaneous power remains positive throughout $0<t<\pi /2$, indicating
that the battery continuously gains energy during this interval. The power
ramp changes sign at $\sin ^{2}t=1/4$, being positive before this point and
negative afterward. Accordingly, the charging power reaches its unique
interior maximum at $t=\pi /6$, whereas the stored energy continues to
increase until $t=\pi /2$. To evaluate the dynamical information matrix, we
substitute the Eq. (S.114) into the Bloch representation introduced in Eq.
(S.109), obtaining%
\begin{equation}
\mathbf{r=}\left( 
\begin{array}{c}
-2x+\frac{4}{3}x^{2} \\ 
2\sqrt{x\left( 1-x\right) }\left( 1-\frac{2}{3}x\right)  \\ 
-1+\frac{8}{3}x-\frac{4}{3}x^{2}%
\end{array}%
\right) .  \tag{S.116}
\end{equation}%
Before evaluating the information matrix, we verify that the SLD-like
operators exist throughout the open charging interval. For the
two-dimensional state $\rho _{a}\left( t\right) $, the full-rank condition
is equivalent to $1-\left\vert \mathbf{r}\right\vert ^{2}>0$. Using Eq.
(S.116), we find%
\begin{equation}
1-\left\vert \mathbf{r}\right\vert ^{2}=\frac{4}{9}xF\left( x\right) , 
\tag{S.117}
\end{equation}%
where $F\left( x\right) =3-10x+12x^{2}-4x^{3}.$ Since $\left. dF\left(
x\right) \right/ dx$ $=2-12\left( x-1\right) ^{2},$ the minimum of $F\left(
x\right) $ on $0<x<1$ occurs at $x=1-\frac{1}{\sqrt{6}}$, where $F\left( 1-%
\frac{1}{\sqrt{6}}\right) =1-\frac{2\sqrt{6}}{9}>0.$ It follows that $%
1-\left\vert \mathbf{r}\right\vert ^{2}>0$ throughout $0<x<1$. Together with 
$q,s>0$, this result establishes that both $\rho _{a}\left( t\right) $ and $%
\rho _{B}\left( t\right) $ are full rank throughout the open charging
interval, ensuring the existence and uniqueness of the Hermitian SLD-like
operators at every finite derivative order. Furthermore, Eq. (S.114) gives $%
0<p\left( t\right) <2/3$ in this interval, so the effective energy
fluctuation $D_{B}^{\text{eff}}=sp\left( t\right) \left( 1-p\left( t\right)
\right) $ is strictly positive.

Substituting Eq. (S.116) and its time derivatives into Eq. (S.113), and
using the definition of the saturation ratio in Eq. (27) of the main text,
we obtain the analytical expressions for the two curves in Fig. 2%
\begin{align}
\eta _{1}\left( x\right) & =\frac{72F\left( x\right) \left( 1-x\right) ^{3}}{%
\left( 2-x\right) \left( 2x^{2}-4x+3\right) A_{11}\left( x\right) },  \notag
\\
\eta _{2}\left( x\right) & =1-\frac{xQ^{2}\left( x\right) }{\left(
2-x\right) \left( 2x^{2}-4x+3\right) \Lambda \left( x\right) },  \tag{S.118}
\end{align}%
where the polynomials entering these expressions are 
\begin{align}
A_{11}\left( x\right) & =-16x^{4}-52x^{3}+168x^{2}-135x+36,  \notag \\
Q\left( x\right) & =4x^{4}-26x^{3}+48x^{2}-54x+27,  \notag \\
\Lambda \left( x\right) & =-8x^{6}+72x^{5}+162x^{4}-468x^{3}  \notag \\
& +405x^{2}-324x+162.  \tag{S.119}
\end{align}%
Since the denominator of the second term in $\eta _{2}\left( x\right) $ is
strictly positive throughout $0<x<1$, Eq. (S.118) shows that the
second-order scalar bound is saturated if and only if $Q\left( x\right) =0$,
which reproduces Eq. (28) of the main text. To establish the uniqueness of
the saturation point, we note that $Q\left( 0\right) =27$, $Q\left( 1\right)
=-1$, and%
\begin{align}
Q^{\prime }\left( x\right) & =-6\left( 1-x\right) \left( 9-7x\right)
-4x^{2}\left( 9-4x\right)   \notag \\
& <0,\text{ }0<x<1.  \tag{S.120}
\end{align}%
The polynomial $Q\left( x\right) $ is therefore strictly decreasing and has
exactly one root within the charging interval. Solving $Q\left( x\right) =0$
and evaluating the saturation ratios in Eq. (S.118) at this root gives%
\begin{equation}
x_{\ast }\simeq 0.949,\text{ }\eta _{1}\left( x_{\ast }\right) \simeq
4.534\times 10^{-3},\text{ }\eta _{2}\left( x_{\ast }\right) =1.  \tag{S.121}
\end{equation}%
At $t_{\ast }=\arcsin \sqrt{x_{\ast }}\simeq 1.344$, the first-order scalar
bound remains far from saturation, with $\eta _{1}\left( t_{\ast }\right)
\simeq 4.534\times 10^{-3}$, whereas including the power ramp leads to exact
saturation of the second-order scalar bound, $\eta _{2}\left( t_{\ast
}\right) =1$. According to the saturation criterion in Eq. (7) of the main
text, $H_{B}^{\perp }$ can therefore be expressed as a real linear
combination of $L^{\left( 1\right) }$ and $L^{\left( 2\right) }$, although $%
L^{\left( 1\right) }$ alone is insufficient. Since $\eta _{1}\leq \eta _{2}$
and the second-order ratio reaches unity only at $x_{\ast }$, the
first-order scalar bound remains strictly unsaturated throughout $0<t<\pi /2$%
. Although the second-order scalar bound is saturated at $t_{\ast }$, the
two matrices in Eq. (4) of the main text cannot be equal at any time during
the open charging interval $0<t<\pi /2$. Throughout this interval, $D_{B}^{%
\text{eff}}>0$ and $\mathcal{I}^{(2)}$ is positive definite, so $D_{B}^{%
\text{eff}}\mathcal{I}^{(2)}$ has rank two, whereas $\mathbf{J}_{B}^{\left(
2\right) }\left( \mathbf{J}_{B}^{\left( 2\right) }\right) ^{\text{T}}$ has
rank at most one. According to Eq. (S.115), the instantaneous charging power
reaches its maximum value $P_{\max }=\left. \sqrt{3}s\right/ 2$ at $t=\pi /6$%
. However, the second-order scalar bound is saturated at $t_{\ast }\simeq
1.344$, when the instantaneous power has decreased to approximately $3.43\%$
of its maximum value. This demonstrates that saturation of the joint bound
on the charging power and its ramp does not require the instantaneous power
to be maximal.

The preceding results show that the first-order scalar bound remains
unsaturated throughout the open charging interval, while the second-order
bound is saturated only at $t=t_{\ast }$. We now determine whether including
higher energy derivatives allows the scalar bound to be saturated at the
remaining charging times. Since the dark-state population remains constant,
the time dependence of the reduced battery state is entirely determined by
the excited-state population $p\left( t\right) $ and the coherence $\chi
\left( t\right) $ of the normalized state $\rho _{a}\left( t\right) $.
According to Eq. (S.108), all SLD-like operators vanish on the dark state,
so the saturation condition in Eq. (7) of the main text reduces to $%
H_{a}^{\perp }=\sum\nolimits_{n=1}^{N}\alpha _{n}L_{a}^{\left( n\right) },$
where $H_{a}^{\perp }$ denotes the restriction of $H_{B}^{\perp }$ to the
subspace spanned by $\left\vert E\right\rangle _{B}$ and $\left\vert
G\right\rangle _{B}$. For the parameters considered here, Eq. (S.106) gives $%
H_{a}^{\perp }=\left( 
\begin{array}{cc}
1-p & 0 \\ 
0 & -p%
\end{array}%
\right) .$ Since $\rho _{a}\left( t\right) $ is full rank throughout $%
0<t<\pi /2$, the Lyapunov equation has a unique Hermitian solution. Taking
the anticommutator of the saturation condition with $\rho _{a}\left(
t\right) $ therefore gives the equivalent relation $\left. \left\{ \rho
_{a},H_{a}^{\perp }\right\} \right/ 2=\sum\nolimits_{n=1}^{N}\alpha _{n}\rho
_{a}^{\left( n\right) }.$ Substituting the matrix representations of $\rho
_{a}$ and $H_{a}^{\perp }$ and comparing their diagonal and off-diagonal
elements, we obtain three real equations for the coefficients $\alpha
_{1},\ldots ,\alpha _{N}$%
\begin{align}
\sum\limits_{n=1}^{N}\alpha _{n}p^{\left( n\right) }& =p\left( 1-p\right) , 
\notag \\
\sum\limits_{n=1}^{N}\alpha _{n}\text{Re}\chi ^{\left( n\right) }& =\frac{%
1-2p}{2}\text{Re}\chi ,  \notag \\
\sum\limits_{n=1}^{N}\alpha _{n}\text{Im}\chi ^{\left( n\right) }& =\frac{%
1-2p}{2}\text{Im}\chi .  \tag{S.122}
\end{align}%
The ground-state diagonal element gives the negative of the first equation
because both sides of the operator equation are traceless. Scalar saturation
therefore requires a single set of real coefficients $\alpha _{n}$ that
simultaneously satisfies all three equations in Eq.~(S.122). The first
equation involves the derivatives of the excited-state population, while the
remaining two involve the derivatives of the real and imaginary parts of the
coherence. At third order, Eq.~(S.122) contains three equations for three
unknown coefficients. Whenever the coefficient matrix is invertible, these
equations admit a unique solution, ensuring that $H_{B}^{\perp }$ can be
expressed as a linear combination of $L^{(1)}$, $L^{(2)}$, and $L^{(3)}$.
Using the population and coherence in Eq. (S.114) and taking all derivatives
with respect to the dimensionless time $t$, we obtain%
\begin{align}
\Delta _{123}(t)& \equiv \left\vert 
\begin{array}{ccc}
p^{(1)} & p^{(2)} & p^{(3)} \\[2pt]
\mathrm{Re}\,\chi ^{(1)} & \mathrm{Re}\,\chi ^{(2)} & \mathrm{Re}\,\chi
^{(3)} \\[2pt]
\mathrm{Im}\,\chi ^{(1)} & \mathrm{Im}\,\chi ^{(2)} & \mathrm{Im}\,\chi
^{(3)}%
\end{array}%
\right\vert   \notag \\
& =\frac{32}{9}\sqrt{x(1-x)}(4x-3).  \tag{S.123}
\end{align}%
Within the open charging interval $0<x<1$, this determinant vanishes only at 
$x=3/4$, corresponding to $t=\pi /3$. At every other interior time, the
coefficient matrix is invertible, and the third-order scalar bound is
therefore saturated. At $t=\pi /3$, the vanishing determinant requires a
separate examination of whether Eq.~(S.122) admits a solution. Direct
evaluation of the state derivatives gives $\rho _{B}^{(3)}=-8\rho
_{B}^{(1)}-2\sqrt{3}\,\rho _{B}^{(2)}.$ By the linearity of the Lyapunov
equation and the uniqueness of its solution, the corresponding SLD-like
operators satisfy the same relation, 
\begin{equation}
L^{(3)}=-8L^{(1)}-2\sqrt{3}\,L^{(2)}.  \tag{S.124}
\end{equation}%
Consequently, any linear combination of the first three derivative operators
can be expressed using $L^{(1)}$ and $L^{(2)}$ alone. Including the third
energy derivative therefore leaves the saturation ratio unchanged.
Evaluating the second-order ratio in Eq. (S.118) at $x=3/4$, we obtain%
\begin{equation}
\eta _{3}\left( \frac{3}{4}\right) =\eta _{2}\left( \frac{3}{4}\right) =%
\frac{272}{515}<1.  \tag{S.125}
\end{equation}%
Thus, the first three energy derivatives are insufficient to saturate the
scalar bound at $t=\pi /3$, even though third-order saturation holds at
every neighboring time. To determine whether including the fourth energy
derivative allows saturation at this exceptional time, we set $\alpha _{3}=0$
in Eq.~(S.122) and examine the coefficient matrix associated with $\alpha
_{1}$, $\alpha _{2}$, and $\alpha _{4}$. Its determinant can be obtained
directly by differentiating Eq.~(S.123) with respect to $t$. Differentiating
either of the first two columns produces a determinant with two identical
columns, so only the derivative of the third column contributes. We
therefore obtain%
\begin{align}
\Delta _{124}(t)& \equiv \left\vert 
\begin{array}{ccc}
p^{(1)} & p^{(2)} & p^{(4)} \\[2pt]
\mathrm{Re}\,\chi ^{(1)} & \mathrm{Re}\,\chi ^{(2)} & \mathrm{Re}\,\chi
^{(4)} \\[2pt]
\mathrm{Im}\,\chi ^{(1)} & \mathrm{Im}\,\chi ^{(2)} & \mathrm{Im}\,\chi
^{(4)}%
\end{array}%
\right\vert   \notag \\
& =\frac{d\Delta _{123}(t)}{dt}  \notag \\
& =-\frac{32}{9}\left( 16x^{2}-18x+3\right) ,  \tag{S.126}
\end{align}%
where we have used $dx/dt=2\sqrt{x(1-x)}$. At $x=3/4$, Eq.~(S.126) gives $%
\Delta _{124}=16/3\neq 0$, ensuring that Eq.~(S.122) admits a solution
involving the first, second, and fourth derivative operators. Hence, $%
H_{B}^{\perp }$ can be expressed as a linear combination of $L^{(1)}$, $%
L^{(2)}$, and $L^{(4)}$ at $t=\pi /3$. At every other interior time,
Eq.~(S.123) establishes that the first three derivative operators already
suffice. Together, these results prove that the fourth-order scalar bound is
saturated throughout the open charging interval. The monotonicity relation
in Eq. (11) of the main text then determines the saturation behavior at
every higher derivative order. Since $\eta _{4}=1$ and $\eta _{4}\leq \eta
_{N}\leq 1$ for $N\geq 4$, we obtain 
\begin{equation}
\eta _{N}(x)=1,\qquad N\geq 4,\quad 0<x<1.  \tag{S.127}
\end{equation}%
Although the number of waveform components increases with $N$, the number of
linearly independent SLD-like operators cannot exceed three. Indeed, each
derivative of the normalized state $\rho _{a}$ is a traceless Hermitian $%
2\times 2$ matrix specified by the three real quantities $p^{(n)}$, $\mathrm{%
Re}\,\chi ^{(n)}$, and $\mathrm{Im}\,\chi ^{(n)}$. The one-to-one
correspondence between these state derivatives and their SLD-like operators
preserves linear independence. Equations~(S.123) and~(S.126) therefore
establish that $\mathrm{rank}\,\mathcal{I}^{(N)}=3$ for every $N\geq 4$. The
information matrix is consequently singular at these orders, and the
saturation ratios are evaluated using the Moore--Penrose pseudoinverse.
These results establish that the minimum derivative order required for
scalar saturation varies during charging. At $t=t_{\ast }$, the
instantaneous power and its ramp suffice to saturate the scalar bound. At $%
t=\pi /3$, the fourth energy derivative is required because the third-order
operator is a linear combination of the first two. At every other interior
time, the minimum derivative order is three.
\begin{figure}[tbp]
\label{FigS1} \centering
\includegraphics[width=0.6\columnwidth]{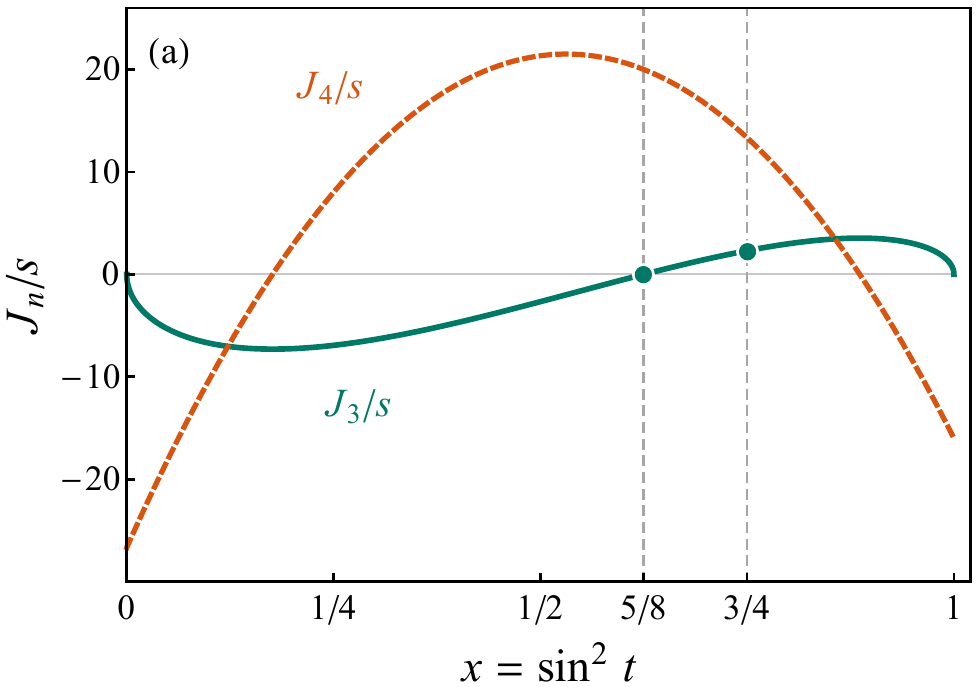}

\medskip
\includegraphics[width=0.6\columnwidth]{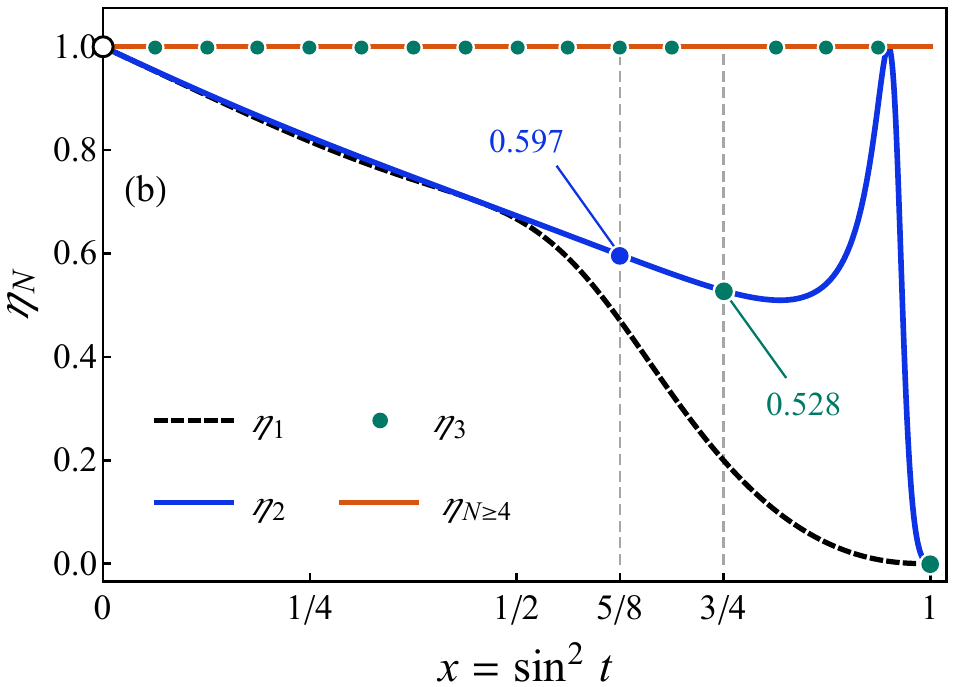}
\caption{{}(Color online) Higher-order energy derivatives and scalar
saturation for the three-level battery with the parameters of Fig. 2. (a)
Third and fourth time derivatives of the stored energy, normalized by $s=1-q$%
, as functions of $x=\sin ^{2}t$. (b) Saturation ratios $\protect\eta _{N}$
for $N=1,2,3$, and $N\geq 4$. The vertical dotted lines mark $x=5/8$ and $%
x=3/4$. The open circle at $x=0$ represents the common limiting value of all
saturation ratios as $x\rightarrow 0^{+}$.}
\end{figure}

The two charging endpoints require separate consideration because the rank
of the reduced battery state or the dynamical information matrix can change
at these times. All endpoint derivatives considered below are evaluated
along the exchange dynamics by taking the corresponding one-sided
derivatives from within the charging interval. At $t=0$, the battery
occupies the mixed state $\rho _{B}(0)=q\Pi _{D}+s\Pi _{G}$, with zero
population in the excited state. Since $P(0)=D_{B}^{\mathrm{eff}}(0)=0$, the
first-order power bound is trivially saturated. However, the normalized
saturation ratio in Eq. (27) of the main text is undefined because both its
numerator and denominator vanish. The limiting behavior of the saturation
ratios follows directly from Eq.~(S.118), which gives $\lim_{x\rightarrow
0^{+}}\eta _{1}(x)=1$. Combining this result with the monotonicity relation $%
\eta _{1}\leq \eta _{N}\leq 1$, we obtain 
\begin{equation}
\lim_{x\rightarrow 0^{+}}\eta _{N}(x)=1,\qquad N\geq 1.  \tag{S.128}
\end{equation}%
The open circle at $x=0$ in Fig.~2 of the main text represents this common
limiting value, although the saturation ratios themselves are undefined at
the initial endpoint. The absence of an excited-state population at $t=0$
also affects the evaluation of the dynamical information matrix. Since $\rho
_{B}(0)$ is rank deficient, the existence of the SLD-like operators must be
examined directly from their defining Lyapunov equations. Equation~(S.114)
gives $p^{(1)}(0)=0$ and $\chi ^{(1)}(0)=-i$, indicating that the coherence
begins to change even though the excited-state population has a vanishing
first derivative. In the ordered basis $\{|D\rangle _{B},|E\rangle
_{B},|G\rangle _{B}\}$, we obtain%
\begin{align}
\rho _{B}^{(1)}(0)& =[0]\oplus s\sigma _{y},  \notag \\
L^{(1)}(0)& =[0]\oplus 2\sigma _{y},  \notag \\
I_{11}^{(1)}(0)& =\mathrm{Tr}\!\left[ \rho _{B}(0)\left( L^{(1)}(0)\right)
^{2}\right] =4s.  \tag{S.129}
\end{align}%
The first-order SLD in Eq.~(S.129) is obtained by setting its diagonal
matrix element on the unoccupied excited state to zero. Any finite Hermitian
operator supported entirely on this state can be added to the solution
without changing its state-dependent norm. The first-order information
therefore equals $4s$ for every finite solution, whereas its limiting value
obtained from the full-rank expression in Eq.~(S.113) is $16s/3$. At second
order, the excited-state population has a nonzero second derivative, $%
p^{(2)}(0)=8/3$. Since $|E\rangle _{B}$ spans the kernel of $\rho _{B}(0)$,
projecting both sides of the second-order Lyapunov equation onto this state
gives%
\begin{align}
\Pi _{E}\rho _{B}^{(2)}(0)\Pi _{E}& =\frac{8s}{3}\Pi _{E}\neq 0,  \notag \\
\frac{1}{2}\Pi _{E}\{\rho _{B}(0),L^{(2)}\}\Pi _{E}& =0.  \tag{S.130}
\end{align}%
The second equality holds for every finite $L^{(2)}$ because $\rho
_{B}(0)\Pi _{E}=\Pi _{E}\rho _{B}(0)=0$. Consequently, the excited-state
diagonal element of the anticommutator necessarily vanishes, while the
corresponding element of the second state derivative equals $8s/3$. The
second-order Lyapunov equation therefore admits no finite solution at $t=0$.
Since every waveform bound considered here with $N\geq 2$ requires $L^{(2)}$%
, the corresponding information matrices cannot be constructed at the
initial endpoint. The Moore--Penrose pseudoinverse accounts for linear
dependence among existing SLD-like operators and cannot compensate for the
absence of a solution to the defining Lyapunov equation. Nevertheless, the
saturation ratios retain the well-defined limits established in Eq.~(S.128).
At $t=\pi /2$, corresponding to $x=1$, Eq.~(S.114) gives $p=2/3$ and $\chi
=-1/3$. The normalized state $\rho _{a}$ and the effective battery-energy
fluctuation are therefore%
\begin{align}
\rho _{a}\left( \frac{\pi }{2}\right) & =\left( 
\begin{array}{cc}
\frac{2}{3} & -\frac{1}{3} \\ 
-\frac{1}{3} & \frac{1}{3}%
\end{array}%
\right) ,  \notag \\
D_{B}^{\mathrm{eff}}\left( \frac{\pi }{2}\right) & =\frac{2s}{9}. 
\tag{S.131}
\end{align}%
Since $\det \rho _{a}=1/9>0$, the reduced battery state remains full rank,
ensuring the existence of the SLD-like operators at every finite derivative
order. Furthermore, the strictly positive effective energy fluctuation
ensures that the saturation ratios are well defined at this endpoint. To
determine the behavior of the energy derivatives, we rewrite the stored
energy in Eq.~(S.115) as $E_{B}(t)=\frac{2s}{3}\left( 1-\cos ^{4}t\right) .$
Expanding around $t=\pi /2$ gives 
\begin{align}
E_{B}(t)& =\frac{2s}{3}-\frac{2s}{3}\left( t-\frac{\pi }{2}\right) ^{4} 
\notag \\
& +O\!\left[ \left( t-\frac{\pi }{2}\right) ^{6}\right] .  \tag{S.132}
\end{align}%
The leading deviation from the final stored energy is fourth order in $t-\pi
/2$. Consequently, the first three energy derivatives vanish, while the
fourth derivative remains nonzero, 
\begin{align}
J_{1}\left( \frac{\pi }{2}\right) & =J_{2}\left( \frac{\pi }{2}\right)
=J_{3}\left( \frac{\pi }{2}\right) =0,  \notag \\
J_{4}\left( \frac{\pi }{2}\right) & =-16s.  \tag{S.133}
\end{align}%
Since the waveform vectors vanish for $N=1,2,3$ and $D_{B}^{\mathrm{eff}}>0$%
, Eq. (27) of the main text immediately gives 
\begin{equation}
\eta _{1}(1)=\eta _{2}(1)=\eta _{3}(1)=0.  \tag{S.134}
\end{equation}%
The failure of scalar saturation at these orders can also be understood
directly from Eq.~(S.122). At the final endpoint, $p^{(1)}=p^{(2)}=p^{(3)}=0$%
, whereas $p(1-p)=2/9$. Hence, no choice of $\alpha _{1},\alpha _{2},\alpha
_{3}$ can satisfy the first equation in Eq.~(S.122), even though the
derivatives of the coherence remain nonzero. Including the fourth energy
derivative changes this conclusion because $p^{(4)}(\pi /2)=-16$. In
particular, the first equation in Eq.~(S.122) now determines $\alpha
_{4}=-1/72$. Moreover, evaluating Eq.~(S.126) at $x=1$ gives 
\begin{equation}
\Delta _{124}\left( \frac{\pi }{2}\right) =-\frac{32}{9}\neq 0.  \tag{S.135}
\end{equation}%
The nonzero determinant guarantees that the remaining coefficients $\alpha
_{1}$ and $\alpha _{2}$ can be chosen to satisfy both equations involving
the coherence, with $\alpha _{3}=0$. The fourth-order scalar bound is
therefore saturated at the final endpoint, and monotonicity ensures that $%
\eta _{N}(1)=1$ for every $N\geq 4$. Combining the results for the open
charging interval and the final endpoint, we obtain the complete analytical
expressions for the third- and higher-order saturation ratios,%
\begin{align}
\eta _{3}\left( x\right) & =\left\{ 
\begin{array}{c}
1,\text{ }0<x<1,\text{ }x\neq \frac{3}{4}, \\ 
\frac{272}{515},\text{ }x=\frac{3}{4}, \\ 
0,\text{ }x=1,%
\end{array}%
\right.   \notag \\
\eta _{N}\left( x\right) & =1,\text{ }N\geq 4,\text{ }0<x\leq 1.  \tag{S.136}
\end{align}%
Together with Eq.~(S.118), these expressions determine the saturation ratios
at every finite derivative order. Figure S1 illustrates how the third and
fourth energy derivatives affect the saturation of the scalar waveform
bound. Differentiating the stored energy in Eq.~(S.115) with respect to the
dimensionless time $t$ and expressing the results in terms of $x=\sin ^{2}t$%
, we obtain%
\begin{align}
\frac{J_{3}}{s}& =\frac{16}{3}\sqrt{x\left( 1-x\right) }\left( 8x-5\right) ,
\notag \\
\frac{J_{4}}{s}& =-\frac{16}{3}\left( 32x^{2}-34x+5\right) ,  \tag{S.137}
\end{align}%
which are plotted in Fig. S1(a). Figure S1(b) compares the corresponding
saturation ratios at successive derivative orders. As shown in Fig. S1(a),
the third energy derivative vanishes at $x=5/8$, where the power ramp
reaches its minimum. Despite $J_{3}=0$, including the third derivative
increases the saturation ratio from $\eta _{2}\simeq 0.597$ to $\eta _{3}=1$%
, as shown in Fig. S1(b). At this point, the third derivative of the
excited-state population vanishes, whereas the third derivative of the
coherence remains nonzero. Moreover, Eq. (S.123) gives $\Delta _{123}\neq 0$%
, confirming that $L^{\left( 3\right) }$ is linearly independent of $%
L^{\left( 1\right) }$ and $L^{\left( 2\right) }$. The three derivative
operators therefore suffice to reproduce $H_{B}^{\perp }$, even though the
third energy derivative itself vanishes. At $x=3/4$, the third energy
derivative is nonzero, with $J_{3}/s=4\sqrt{3}/3$. However, Eq. (S.124)
shows that $L^{\left( 3\right) }$ is a linear combination of $L^{\left(
1\right) }$ and $L^{\left( 2\right) }$. Including the third derivative
consequently leaves the saturation ratio unchanged, giving $\eta _{3}=\eta
_{2}=272/515\simeq 0.528$. These two examples demonstrate that the
improvement obtained by including an additional energy derivative depends on
the linear independence of the corresponding dynamical operators and their
contribution to reproducing $H_{B}^{\perp }$. At the final endpoint $x=1$,
the first three energy derivatives vanish simultaneously, yielding $\eta
_{1}=\eta _{2}=\eta _{3}=0$, whereas the fourth derivative remains nonzero,
with $J_{4}/s=-16$. At both $x=3/4$ and $x=1$, the rank of $\mathcal{I}^{(3)}
$ decreases from three to two, and the fourth-order operator supplies the
additional independent direction required for scalar saturation.
Consequently, all saturation ratios with $N\geq 4$ coincide at unity
throughout $0<x\leq 1$, as illustrated in Fig. S1(b). Complete matrix
equality remains impossible at these orders because the corresponding
information matrices have rank three. The comparison with the preceding
two-level battery illustrates how the evolution of quantum coherence affects
the minimum derivative order required for scalar saturation. In the
two-level example, the reduced battery state remains diagonal in a fixed
energy basis, and the instantaneous power alone saturates the scalar bound
throughout the open charging interval. In the present three-level model,
both the excited-state population and the coherence evolve during charging.
Their time derivatives must simultaneously satisfy the three conditions in
Eq. (S.122), making the power ramp and, at most times, higher energy
derivatives necessary for scalar saturation. The conserved dark-state
population further tightens the waveform bound by reducing the effective
energy fluctuation while leaving all energy derivatives unchanged.


\begin{thebibliography}{99}
\bibitem{1} F. Campaioli, S. Gherardini, J. Q. Quach, M. Polini, and G. M.
Andolina, Colloquium: Quantum batteries, Rev. Mod. Phys. \textbf{96}, 031001
(2024).

\bibitem{2} F. C. Binder, S. Vinjanampathy, K. Modi, and J. Goold,
Quantacell: powerful charging of quantum batteries, New J. Phys. \textbf{17}%
, 075015 (2015).

\bibitem{3} J. Y. Gyhm, D. Rosa, and D. \v{S}afr\'{a}nek, Minimal time
required to charge a quantum system, Phys. Rev. A \textbf{109}, 022607
(2024).

\bibitem{4} S. Seah, M. Perarnau-Llobet, G. Haack, N. Brunner, and S.
Nimmrichter, Quantum speed-up in collisional battery charging, Phys. Rev.
Lett. \textbf{127}, 100601 (2021).

\bibitem{5} F. Mayo and A. J. Roncaglia, Collective effects and quantum
coherence in dissipative charging of quantum batteries, Phys. Rev. A \textbf{%
105}, 062203 (2022).

\bibitem{6} J. Y. Gyhm and U. R. Fischer, Beneficial and detrimental
entanglement for quantum battery charging, AVS Quantum Sci. \textbf{6},
012001 (2024).

\bibitem{7} R. K. Shukla, S. K. Mishra, and U. Sen, Collective dynamics
versus entanglement in quantum battery performance, Phys. Rev. A \textbf{114}%
, 022624 (2026).

\bibitem{8} F. Campaioli, F. A. Pollock, F. C. Binder, L. C\'{e}leri, J.
Goold, S. Vinjanampathy, and K. Modi, Enhancing the charging power of
quantum batteries, Phys. Rev. Lett. \textbf{118}, 150601 (2017).

\bibitem{9} D. Ferraro, M. Campisi, G. M. Andolina, V. Pellegrini, and M.
Polini, High-power collective charging of a solid-state quantum battery,
Phys. Rev. Lett. \textbf{120}, 117702 (2018).

\bibitem{10} J. Y. Gyhm, D. \v{S}afr\'{a}nek, and D. Rosa, Quantum charging
advantage cannot be extensive without global operations, Phys. Rev. Lett. 
\textbf{128}, 140501 (2022).

\bibitem{11} S. Juli\`{a}-Farr\'{e}, T. Salamon, A. Riera, M. N. Bera, and
M. Lewenstein, Bounds on the capacity and power of quantum batteries, Phys.
Rev. Res. \textbf{2}, 023113 (2020).

\bibitem{12} B. Mohan and A. K. Pati, Quantum speed limits for observables,
Phys. Rev. A \textbf{106}, 042436 (2022).

\bibitem{13} L. P. Garc\'{\i}a-Pintos, S. B. Nicholson, J. R. Green, A. del
Campo, and A. V. Gorshkov, Unifying quantum and classical speed limits on
observables, Phys. Rev. X \textbf{12}, 011038 (2022).

\bibitem{14} J. Bringewatt, Z. Steffen, M. A. Ritter, A. Ehrenberg, H. Wang,
B. S. Palmer, A. J. Koll\'{a}r, A. V. Gorshkov, and L. P. Garc\'{\i}%
a-Pintos, Generalized geometric speed limits for quantum observables, Phys.
Rev. Res. 7, 033222 (2025).

\bibitem{15} R. H. Miao, Z. D. Liu, C. X. Ning, Y. C. Hu, H. Zhang, C. F.
Li, and G. C. Guo, Implementation of multiparticle quantum speed limits on
observables, Sci. Adv. \textbf{11}, eady0497 (2025).

\bibitem{16} R. Hamazaki, Quantum velocity limits for multiple observables:
Conservation laws, correlations, and macroscopic systems, Phys. Rev. Res. 
\textbf{6}, 013018 (2024).

\bibitem{17} Y. Tsuda, Bhattacharyya inequality for quantum state
estimation, J. Phys. A: Math. Theor. \textbf{40}, 793 (2007).

\bibitem{18} M. Gessner and A. Smerzi, Hierarchies of frequentist bounds for
quantum metrology: From Cram\'{e}r-Rao to Barankin, Phys. Rev. Lett. \textbf{%
130}, 260801 (2023).

\bibitem{19} X. Z. Liu, Y. H. Yang, M. Gessner, A. Smerzi, W. Li, X. Yang,
and M. X. Luo, Photonic metrology with hierarchic quantum frequentist
bounds, Adv. Photonics Res. \textbf{6}, e202500199 (2025).

\bibitem{20} C. W. Helstrom, Quantum Detection and Estimation Theory
(Academic Press, New York, 1976).

\bibitem{21} S. L. Braunstein and C. M. Caves, Statistical distance and the
geometry of quantum states, Phys. Rev. Lett. \textbf{72}, 3439 (1994).

\bibitem{22} J. Liu, J. Chen, X. X. Jing, and X. Wang, Quantum Fisher
information and symmetric logarithmic derivative via anti-commutators, J.
Phys. A: Math. Theor. \textbf{49}, 275302 (2016).

\bibitem{23} See Supplemental Material for proofs of the waveform bounds and
their saturation conditions, derivations for both battery models, and an
analysis of higher orders and charging endpoints. See also Refs. [24,25] for
the behavior of quantum Fisher information at changes in state rank and Ref.
[26] for the continuity of the generalized inverse.

\bibitem{24} D. \v{S}afr\'{a}nek, Discontinuities of the quantum Fisher
information and the Bures metric, Phys. Rev. A \textbf{95}, 052320 (2017).

\bibitem{25} Y. Ye and X. M. Lu, Quantum Cram\'{e}r-Rao bound for quantum
statistical models with parameter-dependent rank, Phys. Rev. A \textbf{106},
022429 (2022).

\bibitem{26} G. W. Stewart, On the continuity of the generalized inverse,
SIAM J. Appl. Math. \textbf{17}, 33 (1969).

\bibitem{27} R. Penrose, A generalized inverse for matrices, Proc. Cambridge
Philos. Soc. \textbf{51}, 406 (1955).

\bibitem{28} A. Albert, Conditions for positive and nonnegative definiteness
in terms of pseudoinverses, SIAM J. Appl. Math. \textbf{17}, 434 (1969).

\bibitem{29} G. M. Andolina, D. Farina, A. Mari, V. Pellegrini, V.
Giovannetti, and M. Polini, Charger-mediated energy transfer in exactly
solvable models for quantum batteries, Phys. Rev. B \textbf{98}, 205423
(2018).

\bibitem{30} J. Liu, H. Yuan, X. M. Lu, and X. Wang, Quantum Fisher
information matrix and multiparameter estimation, J. Phys. A: Math. Theor. 
\textbf{53}, 023001 (2020).
\end{thebibliography}
\end{document}